\documentclass[aps,prb,amsmath,twocolumn,amssymb,superscriptaddress]{revtex4-2}

\usepackage[english]{babel}
\usepackage{graphicx}
\usepackage{dcolumn}
\usepackage{bm}
\usepackage{multirow}
\usepackage{xspace}
\usepackage{dsfont}
\usepackage[colorlinks=true,allcolors=blue]{hyperref}
\usepackage[table]{xcolor}
\usepackage{float}
\usepackage{braket}

\def\bk{{\bf k}}
\def\bq{{\bf q}}

\def\bE{{\bf E}}

\def\enk{\varepsilon}
\def\hcd{\hat{c}^{\dagger}}
\def\hc{\hat{c}}

\def\had{\hat{a}^{\dagger}}
\def\ha{\hat{a}}
\def\hH{\hat{H}}

\def\htau{\hat{\tau}}

\let\SMaffiliation\affiliation
\let\SMemail\email

\begin{document}

\title{Quantum kinetic theory for the 
ultrafast dynamics of superconductors}

\author{Yiming Pan}
\email{pan@physik.uni-kiel.de}
\affiliation{Institute of Theoretical Physics and Astrophysics,
Kiel University, 24118 Kiel, Germany}
\affiliation{Institute of Physics, University of Rostock,
18059 Rostock, Germany} 

\author{Fabio Caruso}
\email{fabio.caruso@uni-rostock.de}
\affiliation{Institute of Physics, University of Rostock,
18059 Rostock, Germany}

\begin{abstract}
We introduce a quantum-kinetic framework for the ultrafast dynamics of
phonon-mediated superconductors. The main result of this work is a set of coupled
equations of motion that governs the dynamics of the electronic populations, the
Cooper-pair amplitudes, and the superconducting order parameter. These equations
are derived within the formalism of non-equilibrium Green's functions and rely on
the Fan--Migdal and Born--Markov approximations. The framework generalizes the
time-dependent Boltzmann equation to superconductors, seamlessly incorporating the
ultrafast dynamics of Cooper pairs and the renormalization of the order parameter.
We further discuss the application of this framework to nonlinear
electron-phonon interactions.
Earlier approaches to time-resolved superconductivity -- as, e.g., the time-dependent
Bardeen-Cooper-Schrieffer equations and the time-dependent Ginzburg--Landau model --  are recovered as
limiting cases.  Overall, this formalism enables first-principles
investigations of the modification of superconducting order on ultrafast
timescales---as induced, e.g., by the interaction with a strong driving field.
\end{abstract}

\maketitle

\section{Introduction}

The development of ultrafast laser pulses 
has established light as a powerful tool
for controlling materials properties. 
Superconductivity is a particularly compelling target~\cite{simon2026ultrafast,Mitrano2016,Sentef2016,Kozin2025,Claassen2019,Lian2026,Kennes2017,Buzzi2020,ZhangXiong2025}. 
Light can transiently modify the pairing interaction on ultrafast timescales,
providing access to superconducting properties beyond the equilibrium phase diagram.
In phonon-mediated superconductors, photoexcitation
has long been known to enhance superconductivity~\cite{Wyatt1966,Eliashberg1970,Kommers1977}.
More recently, pump-probe optical experiments on K$_3$C$_{60}$ revealed
superconducting-like optical properties far above
the equilibrium $T_c$~\cite{Mitrano2016,Budden2021}. 

A simple rationale for light-enhanced superconductivity can be deduced directly 
from Bardeed-Cooper-Schrieffer (BCS) theory~\cite{BardeenCooperScrieffer_1957}. The critical temperature can be expressed as
$T_c=1.14\,\omega_{\rm D}\, {\rm exp}[-1/(N_{\rm F}U)]$, where $\omega_{\rm D}$ is the  Debye cutoff frequency, $N_{\rm F}$ the electron density of states at the Fermi level, and $U$ the attractive interaction between electrons.
Any perturbation that transiently increases $\omega_{\rm D}$, $N_{\rm F}$, or $U$
is thus expected to enhance $T_c$.
Building on this picture and on more sophisticated concepts,
several protocols have been proposed to enhance superconductivity
with light~\cite{Sentef2016,Kozin2025,Claassen2019,Kennes2017,Eckhardt2024,ZhangXiong2025,Lian2026},
including coherent phonons~\cite{Sentef2016,Kozin2025},
 non-thermal phonon populations~\cite{Kennes2017,Eckhardt2024},
and photoinduced changes of electronic screening~\cite{Lian2026}.

Previous theoretical approaches to the ultrafast dynamics of superconductors
relied primarily on simulations for model systems, based on  
the time-dependent BCS (TD-BCS) equations, the time-dependent Ginzburg-Landau model (TD-GL), or the non-equilibrium Green function  (NEGF) formalism. 
The TD-BCS equations describe the 
coherent dynamics of the order parameter in the collisionless limit 
(i.e., in the absence of electron-phonon scattering). The dynamics is characterized by persistent oscillations of the superconducting gap (Higgs modes), 
following a sudden change of the pairing
interaction~\cite{Barankov2004,Yuzbashyan2006,Gurarie2009,Barankov2006,Barankov2006_2,Scaramazza2019,Dyke2024,Kemper2015}. 
The TD-GL theory, conversely, 
focuses on the complementary limit, 
it describes the relaxation dynamics of the order parameter 
close to $T_c$~\cite{AbrahamsTsuneto1966,Stoof1993,SadeMelo1993,Baranov1998,Machida2006,Gassner2024,ChenLaw2024,SunMaciejko2025,Yerzhakov2026},
and it has been employed to model light-enhanced
superconductivity~\cite{Curtis2019,YangCaoKennes2026}.
NEGF methods capture both regimes
by treating coherent dynamics and scattering on equal
footing~\cite{Kemper2015,Sentef2016,Grankin2026},
but the propagation of two-time Green's functions
makes them computationally too demanding for realistic electronic structure calculations. 
The relaxation of carriers in nonequilibrium superconductivity has further been addressed via Boltzmann-type equation \cite{ChangScalapino1977}, whereby the time-evolution of the
superconducting gap follows from combining nonequilibrium distribution 
functions for electrons and phonons with  the equilibrium gap equation.
This approach has recently been applied to model the ultrafast dynamics 
of superconducting order in Pb, K$_3$C$_{60}$, and other phonon-mediated superconductors from first principles~\cite{simon2026ultrafast}.  

Overall, these earlier studies identify a gap in the theory
of non-equilibrium superconductivity. 
A set of closed, dissipative equations of motion that treat excitation, dynamics, and relaxation of electrons and Cooper pairs is still lacking.
Moreover, earlier studies have thus far focused primarily on model Hamiltonians,
leaving mostly uncharted the multiband, multimode, and momentum-resolved
electron-phonon interactions (EPIs) that distinguish real materials
from model systems and that are essential for ab initio simulations. 

In this manuscript, we formulate a dissipative quantum kinetic theory
for the ultrafast dynamics  of superconductors. 
Our derivation is based on the NEGF~\cite{Lipavsky1986,Joost2020,Schlunzen2020,Bonitz_review,Karlsson2021,Perfetto2022,PerfettoStefanucci2023,Stefanucci_prx2023,G_Marini2026}  and ab-initio electron-phonon interaction (EPI) formalism \cite{Giustino_rmp2017}, 
and it relies on the Fan--Migdal and Born--Markov approximations. Similar approaches have been employed in previous works on the derivation of effective Bloch equations for photoexcited semiconductors~\cite{Kuznetsov1991,KuhnRossi1992,SchilpKuhn1994,Rossi2002,Marini_2013,Sangalli_2015,Sangalli_20152,deMelo2016,MolinaSanchez2017,Stefanucci2024,Simoni2025,mocatti2026nonequilibrium}. 
Since we start from the full Hamiltonian
of coupled electrons and phonons, our formalism retains the dependence 
on band, phonon mode, and momentum which is required 
for ab initio implementations and for applications to real materials.
Our theory recovers the time-dependent Boltzmann equation (TDBE),
the TD-BCS equations, and the TD-GL equation as limiting cases,
and it thus unifies the kinetic and order-parameter descriptions
of non-equilibrium superconductivity.
This framework paves the way to predictive ab initio simulations
of the ultrafast dynamics of superconductors,
such as the photoinduced suppression and recovery of the superconducting gap
and the light-induced control of superconductivity in real materials.

The manuscript is structured as follows.
In Sec.~\ref{eq:eq}, we introduce the quantum kinetic equations for superconductors.
Their derivation within the NEGF formalism in Nambu space
is outlined in Sec.~\ref{sec:der},
first for the linear (Sec.~\ref{sec:1epi}) and then for the nonlinear (Sec.~\ref{sec:2epi})
EPI.
In Sec.~\ref{sec:limits}, we show that the TD-BCS equations (Sec.~\ref{sec:TD-BCS})
and the TD-GL equation (Sec.~\ref{sec:TD-GL})
are recovered as limiting cases of our framework.
The initial conditions, the coupling to external fields,
and the application of the formalism to light-induced superconductivity
are discussed in Sec.~\ref{sec:discussion}.
Our concluding remarks are reported in Sec.~\ref{sec:conclusions}.

\section{Quantum Kinetic equations for dynamics of superconductivity}\label{eq:eq}
To investigate the ultrafast dynamics of superconductors, we start from the Hamiltonian of the coupled electron-phonon system: 
\begin{align}\label{eq:H}
 \hH&= 
 \hH_e + \hH_{\rm ph} 
 + \hH_{\rm eph} \quad. 
\end{align}
$ \hH_e$ and $\hH_{\rm ph}$ are the 
electron and phonon Hamiltonian operators, respectively, defined as: 
\begin{align}
 \hH_e  &= \sum_{n\bk \sigma} \enk_{n\bk\sigma} \hcd_{n\bk\sigma}\hc_{n\bk\sigma}\quad, \\ 
 \hH _{\rm ph}&=\sum_{\bq\nu}\hbar\omega_{\bq\nu}\had_{\bq\nu}\ha_{\bq\nu}\quad.
\end{align}
 $\enk_{n\bk\sigma}$ is the single-particle energy of an electron in band $n$, with crystal momentum $\bk$, and spin $\sigma$. $\omega_{\bq\nu}$ is the frequency of the $\nu$-th phonon mode with wave vector $\bq$. 
$\hcd_{n\bk\sigma}$ and $\hc_{n\bk\sigma}$  ($\had_{\bq\nu}$ and $\ha_{\bq\nu}$) are fermionic (bosonic) creation and annihilation operators, which obey standard anti-commutation (commutation) relations.
The sums over $\bk$ and $\bq$ run over crystal momenta in the Brillouin zone. 
The EPI at linear order in the nuclear displacements
is given by: 
    \begin{align}
	& \hH_{\rm eph}=
    \frac{1}{\sqrt{N_{p}}}
    \sum_{mn\bk\sigma}\sum_{\bq\nu}g_{mn}^\nu(\bk,\bq)\hcd_{m\bk+\bq\sigma}\hc_{n\bk\sigma} \hat Q_{\bq\nu} \quad,
\end{align} 
where $N_p$ is the number of unit cell in the Born--von-K\'arm\'an supercell, and 
$\hat Q_{\bq\nu} = \hat a_{\bq\nu} + \hat a^\dagger_{-\bq\nu}$. The discussion of nonlinear EPIs is postponed to Sec.~\ref{sec:2epi}.
The EPI matrix element is defined as: \cite{Giustino_rmp2017}
\begin{align}
    g_{mn}^{\nu}(\bk,\bq) &= \bra{u_{m\bk+\bq\sigma}} \partial_{\bq\nu}\hat v_{\rm KS}\ket{u_{n\bk\sigma}}_{\rm uc} \quad.
\end{align}
$\ket{u_{n\bk\sigma}}$ is the cell-periodic part of the Bloch state $\ket{\psi_{n\bk\sigma}} = e^{i\bk \bf r}\ket{u_{n\bk\sigma}} $, $v_{\rm KS}$ denotes the Kohn-Sham potential and $\partial_{\bq\nu} v_{\rm KS}$ its variation due to a phonon displacement, and integrals are conducted on the unit cell (uc). 
We consider systems without spin-orbit coupling, such that the electron-phonon matrix elements are diagonal in the spin variable and independent of it \cite{Schlipf2021}. We further assume time-reversal  symmetry, $\enk_{n-\bk}=\enk_{n\bk}$ and  $\omega_{-\bq\nu}=\omega_{\bq\nu}$.

The dynamics of the condensate is described by the joint time evolution of the Cooper pair amplitude $\kappa_{n\bk}=\langle\hc_{n-\bk\downarrow}\hc_{n\bk\uparrow}\rangle$, 
 the electronic distribution $f_{n\bk}=\langle\hcd_{n\bk\uparrow}\hc_{n\bk\uparrow}\rangle = \langle\hcd_{n\bk\downarrow}\hc_{n\bk\downarrow}\rangle$, and the gap 
 function $\Delta_{n\bk}$. 
 The problem of formulating quantum kinetic equations for the non-equilibrium dynamics of superconductors thus consists in deriving, starting from the Hamiltonian of Eq.~\eqref{eq:H}, a closed set of equations of motion that couples the pair amplitudes $\kappa_{n\bk}$, the quasiparticle occupations $f_{n\bk}$, and the superconducting gap $\Delta_{n\bk}$, within well-controlled and systematically improvable approximations. Additionally, we seek a form of these equations suitable for implementation in ab initio codes, i.e., one that explicitly retains the dependence on electronic band ($n,m$) and phonon branch ($\nu$) indices as well as on crystal momenta ($\bk,\bq$). In Sec.~\ref{sec:der}, we show that this problem can be addressed within the non-equilibrium Green's function formalism in Nambu space, by combining the Fan-Migdal approximation for the electron--phonon self-energy with the Born--Markov approximation. This procedure yields the following closed set of equations of motion for $\kappa_{n\bk}$, $f_{n\bk}$, and $\Delta_{n\bk}$:
\begin{align}
&\partial_t f_{n\bk}
+\frac{2}{\hbar}{\rm Im}\left[\Delta_{n\bk}^*\kappa_{n\bk}\right]
=\Gamma^{\rm eph}_{n\bk}
\quad,
\label{eq:f_eph} \\
&\partial_{t}\kappa_{n\bk} +\frac{2i}{\hbar}\tilde\enk_{n\bk}\kappa_{n\bk} 
 +\frac{i}{\hbar}(1-2f_{n\bk})\Delta_{n\bk}=\Gamma_{n\bk}^{{\rm Cph}}\quad,
\label{eq:kappa_eph}\\
&\Delta_{n\bk}=N_p^{-1}\sum_{m\bq}
U_{mn}(\bk,\bq)
 \kappa_{m\bk+\bq} \label{eq:sc_gap}\quad .
\end{align}
where $\partial_t = \partial/\partial t$ and we introduced 
the abbreviation $\tilde\varepsilon_{n\bk}=\varepsilon_{n\bk}+\Sigma_{n\bk}^{\rm FM}$. 
The pairing interaction entering the gap equation, Eq.~\eqref{eq:sc_gap},  is defined by:
\begin{align}\label{eq:U_eff_ph} 
U_{mn}(\bk,\bq)
=&\sum_{\nu}|g_{mn}^{\nu}(\bk,\bq)|^2 \\
&\times\frac{2\hbar\omega_{\bq\nu}}{(\enk_{m\bk+\bq}-\enk_{n\bk}+i\hbar\eta)^2-(\hbar\omega_{\bq\nu})^2}  \quad.  \nonumber
\end{align} 
The collision integral $\Gamma_{n\bk}^{\rm eph}$ due to the EPIs accounts for changes of the electronic occupations  $f_{n\bk}$ 
due to absorption or emission of phonons, and it is defined as:
\begin{align}\label{eq:Gamma_eph}
\Gamma&_{n\bk}^{\rm eph} = \frac{2\pi}{\hbar N_p}\sum_{m\bq\nu}|g^{\nu}_{mn}(\bk,\bq)|^2 \times \\ 
\times&\left[ (n_{\bq\nu}+1)(1-f_{n\bk})f_{m\bk+\bq}\,
\delta(\enk_{n\bk}-\enk_{m\bk+\bq}+\hbar\omega_{\bq\nu}) \right. \nonumber\\
&{}- n_{\bq\nu}(1-f_{m\bk+\bq})f_{n\bk}\,
\delta(\enk_{n\bk}-\enk_{m\bk+\bq}+\hbar\omega_{\bq\nu}) \nonumber \\
&{}+ n_{\bq\nu}(1-f_{n\bk})f_{m\bk+\bq}\,
\delta(\enk_{n\bk}-\enk_{m\bk+\bq}-\hbar\omega_{\bq\nu}) \nonumber \\
& \left. {}- (n_{\bq\nu}+1)(1-f_{m\bk+\bq})f_{n\bk}\,
\delta(\enk_{n\bk}-\enk_{m\bk+\bq}-\hbar\omega_{\bq\nu}) \right]. \nonumber
\end{align}
The collision integral $\Gamma_{n\bk}^{\rm Cph}$ governs the change of the pair amplitude $\kappa_{n\bk}$ due to phonon scattering, and it is given by: 
\begin{align}
\Gamma_{n\bk}^{\rm Cph} = -\frac{i}{\hbar N_p}&\sum_{m\bq\nu}|g^{\nu}_{mn}(\bk,\bq)|^2 \\ 
&\times\nonumber\left[\frac{(2n_{\bq\nu}+1)\,\kappa_{m\bk+\bq}}{\enk_{m\bk+\bq}-\enk_{n\bk}+\hbar\omega_{\bq\nu}+i\hbar\eta}
\right.\\ 
&\quad\quad\quad\left. + \frac{(2n_{\bq\nu}+1)\,\kappa_{m\bk+\bq}}{\enk_{m\bk+\bq}-\enk_{n\bk}-\hbar\omega_{\bq\nu}+i\hbar\eta}\right]
. \nonumber
\end{align}
The single-particle energies on the left-hand side of Eq.~\eqref{eq:kappa_eph} are renormalized by the Fan–Migdal self-energy: 
\begin{align}\label{sigmafm-eq}
\Sigma_{n\bk}^{\rm FM} = \frac{1}{N_p}&\sum_{m\bq\nu}|g^{\nu}_{mn}(\bk,\bq)|^2  \\
&\times\left[\frac{n_{\bq\nu}+1-f_{m\bk+\bq}}{\enk_{n\bk}-\enk_{m\bk+\bq}-\hbar\omega_{\bq\nu}+i\hbar\eta} \nonumber
\right. \\ 
&\quad\quad\quad\left.
+\frac{n_{\bq\nu}+f_{m\bk+\bq}}{\enk_{n\bk}-\enk_{m\bk+\bq}+\hbar\omega_{\bq\nu}+i\hbar\eta}\right]\nonumber \quad.
\end{align}
Equations~\eqref{eq:f_eph}--\eqref{eq:sc_gap},
together with the definitions in Eqs.~\eqref{eq:U_eff_ph}--\eqref{sigmafm-eq},
are the central result of this work.
They recast the non-equilibrium dynamics of superconductors
as a closed set of coupled differential equations
for the electronic occupations, the Cooper-pair amplitudes,
and the superconducting gap.
Since these equations explicitly retain band, phonon-branch, and momentum indices,
as well as the full electron--phonon matrix elements,
they are directly suited for ab initio simulations
of non-equilibrium superconductivity.
As a consistency check, we note that in the normal phase,
where $\kappa_{n\bk}=0$ and hence $\Delta_{n\bk}=0$,
Eq.~\eqref{eq:f_eph} reduces to the TDBE~\cite{Caruso2022,PanCaruso2023,PanCaruso2024}.
We further emphasize that several approaches previously employed
to describe time-dependent phenomena in superconductors,
such as the TD-BCS approximation~\cite{Barankov2004,Yuzbashyan2006,Gurarie2009,Barankov2006_2,Dyke2024,Scaramazza2019}
and the TD-GL model~\cite{SadeMelo1993,Machida2006,ChenLaw2024},
can be retrieved as limiting cases of Eqs.~\eqref{eq:f_eph}-\eqref{eq:sc_gap}.
The relation to these approaches is discussed in detail in Sec.~\ref{sec:limits}.

\section{Derivation of the equations of motion}\label{sec:der}

In the following, we outline the derivation of the quantum kinetic equations for superconductors.
We first summarize the fundamentals of the NEGF formalism
in Nambu space (Sec.~\ref{sec:nambu}).
In Secs.~\ref{sec:1epi} and \ref{sec:2epi}, we apply this framework
to the first- and second-order EPIs, respectively.

\subsection{Nambu formalism for superconductivity}\label{sec:nambu}

\begin{figure*}
\centering
\includegraphics[width=0.8\textwidth]{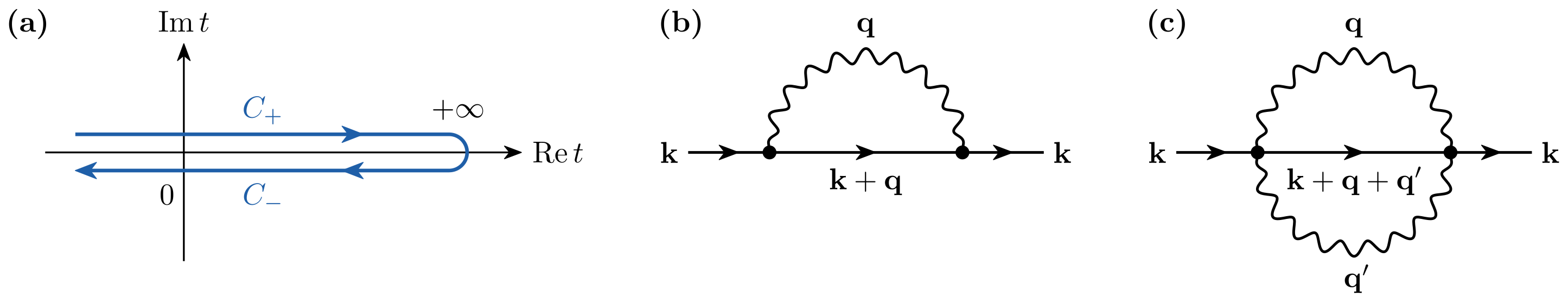}
\caption{(a) Schematic illustration of the Keldysh contour $C$, consisting of the forward branch $C_+$ and the backward
branch $C_-$ running along the real time axis. (b) Feynman diagram of the Fan-Migdal self energy for linear EPI. (c)  Lowest-order self-energy diagram for the nonlinear EPI.}
\label{fig:fig1}

\end{figure*}
In order to derive the quantum kinetic equations for superconductors, we start from the contour-ordered Nambu-Gorkov Green's function, which can be expressed as a $2\times2$ matrix in Nambu space:
\begin{align}
    &\mathcal{G}^C_{nn'\bk}(t,t')= \\&-\frac{i}{\hbar}
    \begin{pmatrix}
    \langle\mathcal{T}_c\hc_{n\bk\uparrow}(t)\hcd_{n'\bk\uparrow}(t')\rangle & \langle\mathcal{T}_c\hc_{n\bk\uparrow}(t)\hc_{n'-\bk\downarrow}(t')\rangle \\
    \langle\mathcal{T}_c\hcd_{n-\bk\downarrow}(t)\hcd_{n'\bk\uparrow}(t')\rangle & \langle\mathcal{T}_c\hcd_{n-\bk\downarrow}(t)\hc_{n'-\bk\downarrow}(t')\rangle
    \end{pmatrix}\quad.\nonumber
\end{align}
$\mathcal{T}_c$ is the time-ordering operator along the Keldysh contour
shown in Fig.~\ref{fig:fig1}(a).
The diagonal elements of $\mathcal{G}^C_{nn'\bk}$ describe the dynamics
of single-particle electronic excitations,
whereas the off-diagonal elements are the anomalous Green's functions,
which describe the dynamics of Cooper pairs.
In particular, $\mathcal{G}^C_{nn'\bk}(t,t')$ reduces to the lesser Green's function
$\mathcal{G}^{<}_{nn'\bk}(t,t')$ for $t\in C_+$ and $t'\in C_-$,
and to the greater Green's function $\mathcal{G}^{>}_{nn'\bk}(t,t')$
for $t\in C_-$ and $t'\in C_+$.
For a given approximation to the self-energy, and neglecting initial correlations,
the time evolution of $\mathcal{G}^{\gtrless}_{nn'\bk}$ is governed by
the Kadanoff--Baym equations \cite{Haug2008,Lipavsky1986}:
\begin{align}
&\left[i\hbar\partial_t\htau_0-{\bf H}_{\bk}\right]\bm{\mathcal{G}}^{\gtrless}_{\bk}(t,t')\label{eq:left} \\\nonumber
&=\int_{-\infty}^{+\infty} d\bar{t}\,\Big[{\bm \Sigma}_{\bk}^R(t,\bar{t})\,\bm{\mathcal{G}}^{\gtrless}_{\bk}(\bar{t},t')+{\bm \Sigma}_{\bk}^{\gtrless}(t,\bar{t})\,\bm{\mathcal{G}}^{A}_{\bk}(\bar{t},t')\Big], \\
&\bm{\mathcal{G}}^{\gtrless}_{\bk}(t,t')\left[-i\hbar\overleftarrow{\partial}_{t'}\htau_0-{\bf H}_{\bk}\right] \label{eq:right} \\\nonumber
&=\int_{-\infty}^{+\infty} d\bar{t}\,\Big[\bm{\mathcal{G}}_{\bk}^R(t,\bar{t})\,{\bm \Sigma}^{\gtrless}_{\bk}(\bar{t},t')+\bm{\mathcal{G}}_{\bk}^{\gtrless}(t,\bar{t})\,{\bm \Sigma}^{A}_{\bk}(\bar{t},t')\Big]. 
\end{align}
where the symbol $\overleftarrow{\partial}_{t}$ indicates that the time derivative is applied to the 
term on the left of the bracket.
Here and below, we use bold symbols to denote the $2N_b\times2N_b$ matrix form of the Green function $\bm{\mathcal{G}}$,  
self-energy ${\bm \Sigma}$,  and mean-field Hamiltonian $ {\bf H}$. $N_b$ is the number of bands, and  $\tau_0$ is the identity matrix. The superscript $R(A)$ denotes the retarded (advanced) components of the Green's function and  self energy. 
 We further introduced 
the  mean-field Hamiltonian in  Nambu space: 
\begin{align}
    {H}_{nm\bk}=\delta_{nm}
    \begin{pmatrix}
        \enk_{n\bk\uparrow} &0\\
        0 & -\enk_{n-\bk\downarrow}
    \end{pmatrix}\quad.
\end{align} 
The  dynamics of electronic distribution $f_{n\bk}$ and Cooper pair $\kappa_{n\bk}$ only requires the knowledge of the density matrix ${\bm \rho}_{\bk}(t)=-i\hbar\bm{  \mathcal{G}}^{<}(t,t)$. In particular: 
\begin{align}\label{eq:dmat1}
    \rho_{nn\bk}(t) =
    \begin{pmatrix}
        f_{n\bk\uparrow}(t) &\kappa_{n\bk}(t)\\
        \kappa^*_{n\bk}(t) & 1-f_{n-\bk\downarrow}(t)
    \end{pmatrix}\quad. 
\end{align}
To derive an equation of motion for the electronic occupations $f_{n\bk}$ and Cooper pairs $\kappa_{n\bk}$, we 
express the time derivative of Eq.~\eqref{eq:dmat1}  as: 
\begin{align}
\partial_t{\rho}_{nn'\bk}(t) &= -i\hbar  
\partial_t\mathcal{G}_{nn'\bk}^<(t_1,t_2)\Big|_{\substack{t_1=t\\t_2=t}}\\ &=-i\hbar\big[\partial_{t_1}+\partial_{t_2}\big]_{\substack{t_1=t\\t_2=t}}\mathcal{G}_{nn'\bk}^<(t_1,t_2)
\nonumber \quad.
\end{align}
Substitution of Eqs.~\eqref{eq:left} and \eqref{eq:right} yields: 
\begin{widetext}
\begin{align}
    \partial_t\htau_0\rho_{nn'\bk}(t)& +\frac{i}{\hbar} \left[{\bf H}_{\bk},{\bm \rho}_{\bk}\right]_{nn'}  
    = \nonumber
\\
    &-\int_{-\infty}^{+\infty}d\bar{t}\left[{\bm \Sigma}_{\bk}^R(t,\bar{t})\bm{  \mathcal{G}}^{<}_{\bk}(\bar{t},t)+{\bm \Sigma}_{\bk}^{<}(t,\bar{t})\bm{  \mathcal{G}}^{A}_{\bk}(\bar{t},t) 
    - \bm{  \mathcal{G}}_{\bk}^R(t,\bar{t}){\bm \Sigma}_{\bk}^<(\bar{t},t)-\bm{  \mathcal{G}}_{\bk}^<(t,\bar{t}){\bm \Sigma}_{\bk}^A({\bar{t},t})\right]_{nn'}.
\end{align}
By expressing the retarded and advanced part of $\bm{\mathcal{G}}$  
and ${\bm \Sigma}$ in terms of their greater and lesser parts $X^{R/A}(t,t')=X^{\delta}(t)\delta(t-t')\pm\theta(\pm t\mp t')\left[X^>(t,t')-X^<(t,t')\right]$~\cite{Stefanucci2024,Kuznetsov1991} -- where $X^{\delta}$ indicates the singular part of $X$ -- 
one obtains: 
\begin{align}
    \partial_t\htau_0\rho_{nn'\bk}(t) +\frac{i}{\hbar} \left[{\bf H}_{\bk}+{\bm \Sigma}_\bk^{\delta}(t),{\bm \rho}_{\bk}\right]_{nn'} 
    = -&\int_{-\infty}^td\bar{t}\left[{\bm \Sigma}_\bk^>(t,\bar{t})\bm{  \mathcal{G}}^{<}_{\bk}(\bar{t},t)-{\bm \Sigma}_{\bk}^{<}(t,\bar{t})\bm{  \mathcal{G}}^{>}_{\bk}(\bar{t},t) \right]_{nn'} + {\rm H.c.}\label{eq:GF+GKBA} \quad.
\end{align}
\end{widetext}
Equation~\eqref{eq:GF+GKBA} is the exact equation of motion of the Nambu density matrix, yet it is of limited practical use since it requires knowledge of the exact Green function and self-energy. To proceed further, approximations for the Green function and self-energy must be introduced. In the following section, we limit the discussion to the lowest-order self energy for linear and nonlinear electron-phonon couplings. In this case, the self-energy has no time-local component and the quantity ${\bm \Sigma}_\bk^{\delta}(t)$ disappear from Eq.~\eqref{eq:GF+GKBA}. 

\subsection{Linear EPI}\label{sec:1epi}

Here we briefly outline the procedure and main approximations applied to derive 
the quantum kinetic equations for superconductors, 
Eqs.~\eqref{eq:f_eph}-\eqref{eq:sc_gap}, starting from Eq.~\eqref{eq:GF+GKBA}. A detailed step-by-step derivation is reported in the Supplemental Materials (SM). 

To close Eq.~\eqref{eq:GF+GKBA}, we approximate the two-time Green’s functions in the collision integral
by the generalized Kadanoff-Baym ansatz (GKBA)~\cite{Lipavsky1986},
\begin{align} \label{eq:gkba}
\bm{\mathcal{G}}^{\gtrless}_{\bk}(t,t’)=i\hbar\left[\bm{\mathcal{G}}^{R}_{\bk}(t,t’)\,\bm{\mathcal{G}}^{\gtrless}_{\bk}(t’,t’)
-\bm{\mathcal{G}}^{\gtrless}_{\bk}(t,t)\,\bm{\mathcal{G}}^{A}_{\bk}(t,t’)\right],
\end{align}
with $\bm{\mathcal{G}}^<_{\bk}(t,t)=i\hbar^{-1}\bm{\rho}_{\bk}(t)$ and $\bm{\mathcal{G}}^>_{\bk}(t,t)=-i\hbar^{-1}[1-\bm{\rho}_{\bk}(t)]$.
We replace the propagators with the normal-state single-particle ones,
$\bm{\mathcal{G}}^{R}_{\bk}(t,t’)=-{i}{\hbar^{-1}}\theta(t-t’)\,e^{-{i}{\bf H}_{\bk}(t-t')/\hbar}$
and $\bm{\mathcal{G}}^{A}_{\bk}(t,t’)=[\bm{\mathcal{G}}^{R}_{\bk}(t’,t)]^\dagger$. 

For the electron self-energy, we  retain the lowest-order contribution arising from the linear EPI, 
whereas the case of nonlinearities is discussed in Sec.~\ref{sec:2epi}. 
In this limit, the electron self energy 
coincides with the  Fan-Migdal self energy (schematically shown in Fig.~\ref{fig:fig1}~(b) as a Feynman diagram). Its  lesser and greater components can be expressed  as~\cite{Haug2008,Stefanucci_prx2023,Giustino_rmp2017}:
\begin{align}\label{eq:sigmader}
    \Sigma_{nn'\bk}^{\gtrless}(t,t') =\frac{i\hbar}{N_{p}}&\sum_{m\bq\nu} 
    g^{\nu}_{mn}(\bk,\bq)[g_{mn'}^{\nu}(\bk,\bq)]^*  \\ \nonumber
    &\times \htau_3\mathcal{G}^{\gtrless}_{m\bk+\bq}(t,t')\htau_3D^{\gtrless}_{\bq\nu}(t,t') \quad.
\end{align}
Here, we introduced the non-interacting phonon propagator: 
\begin{align}
    D^{\gtrless}_{\bq\nu}&(t,t')= 
    \\ 
    &-\frac{i}{\hbar}\left[(n_{\bq\nu}+1)e^{\mp i\omega_{\bq\nu}(t-t')}+n_{\bq\nu}e^{\pm i \omega_{\bq\nu}(t-t')}\right]\quad.
    \nonumber
\end{align} 
Substitution of Eqs.~\eqref{eq:gkba} and \eqref{eq:sigmader} into Eq.~\eqref{eq:GF+GKBA}, and upon application of the Born-Markov 
approximation, after some algebraic manipulations one finally obtains the equations of motions for superconductors, Eqs.~\eqref{eq:f_eph}-\eqref{eq:sc_gap} \cite{SM}. 

\subsection{Nonlinear EPI}\label{sec:2epi}

Below we discuss the influence of non-linear EPI on the 
ultrafast dynamics of superconductors. 
The second-order EPI Hamiltonian is given by: 
    \begin{align}
\hat H _{\rm eph}^{(2)} = &\frac{1}{N_{p}}
\sum_{mn\bk}\sum_{\nu\nu'\bq\bq'}g_{mn}^{\nu\nu'}(\bk,\bq,\bq')\hcd_{m\bk+\bq+\bq'}\hc_{n\bk}
\hat Q_{\bq\nu} \hat Q_{\bq'\nu'} \label{eq:Hamil_nonlin_eph}\nonumber, 
    \end{align}
with the second-order matrix element defined as:
         \begin{align}
    g_{mn}^{\nu\nu'}(\bk,\bq,\bq') &= \frac{1}{2} \bra{u_{m\bk+\bq+\bq'}} \partial_{\bq\nu}\partial_{\bq'\nu'}\hat v_{\rm KS}\ket{u_{n\bk\sigma}}_{\rm uc}\quad.
        \end{align}
Previous theoretical works suggested that nonlinear EPIs
can enhance the pairing interaction and, thereby,
superconductivity~\cite{Kennes2017,HanKivelson2024,Sentef_nonlineareph_2017,GrankinHafezi2021}.
In the following, we show that this mechanism can be included
in the quantum kinetic framework introduced in the previous section.
In analogy to Eq.~\eqref{eq:sigmader}, the lowest-order contribution
to the electron self-energy arising from $\hat H^{(2)}_{\rm eph}$,
shown in Fig.~\ref{fig:fig1}(c), reads~\cite{Houtput2025,ENTINWOHLMAN19831}:
\begin{widetext}
\begin{align}
\Sigma_{nn'\bk}^{\rm 2ph,\gtrless}(t,t') =-\frac{2\hbar^2}{N_p^2}\sum_{m}\sum_{\bq\nu\bq'\nu'} g_{mn}^{\nu\nu'}(\bk,\bq,\bq')[g_{mn'}^{\nu\nu'}(\bk,\bq,\bq')]^*\htau_3\mathcal{G}^{\gtrless}_{m\bk+\bq+\bq'}(t,t')\htau_3D^{\gtrless}_{\bq\nu}(t,t')D^{\gtrless}_{\bq'\nu'}(t,t')\label{eq:fan_migdal_2ph} \quad. 
\end{align}
Following the same procedure as in Sec.~\ref{sec:1epi}, i.e.,
applying the GKBA and the Born--Markov approximation to Eq.~\eqref{eq:GF+GKBA}
(see the SM~\cite{SM} for details),
we obtain equations of motion of the same form as
Eqs.~\eqref{eq:f_eph}--\eqref{eq:sc_gap},
in which two-phonon processes contribute additional terms
to the self-energy, the collision integrals, and the pairing interaction.
In particular, the single-particle energies are renormalized by 
\begin{align}
    \Sigma^{\rm 2ph}_{n\bk} = \frac{2}{N_p^2}\sum_{\substack{m\bq\bq'\nu\nu'\\s=\pm1, s'=\pm1}} |g_{mn}^{\nu\nu'}(\bk, \bq,\bq')|^2\frac{n_{\bq\nu}^sn_{\bq'\nu'}^{s'}(1-f_{m\bk+\bq+\bq'})+n_{\bq\nu}^{-s}n_{\bq'\nu'}^{-s'}f_{m\bk+\bq+\bq'}}{\enk_{n\bk}-\enk_{m\bk+\bq+\bq'}-s\hbar\omega_{\bq\nu}-s'\hbar\omega_{\bq\nu'}+i\hbar\eta} \label{eq:self_energy_2ph} \quad,
\end{align}
where we introduced the abbreviation $n_{\bq\nu}^s = n_{\bq\nu}+({1+s})/{2}$. 
This expression is consistent with the expression derived in previous works~\cite{ENTINWOHLMAN19831}. 
Real two-phonon processes, i.e., the simultaneous emission or absorption of two phonons,
give rise to an additional collision integral for the pair amplitudes:
\begin{align}
    \Gamma_{n\bk}^{\rm C2ph}=-&\frac{2i}{\hbar N_p^2}
    \sum_{{m\bq\bq'\nu\nu'}}
    \sum_{s,s'= \pm}
    |g_{mn}^{\nu\nu'}(\bk,\bq,\bq')|^2  \nonumber \\
    &\times\left[\frac{n_{\bq\nu}^{s} n_{\bq'\nu'}^{s'} \kappa_{m\bk+\bq+\bq’}}{\enk_{m\bk+\bq+\bq'}-\enk_{n\bk}+s\hbar\omega_{\bq\nu}+s'\hbar\omega_{\bq'\nu'}+i\hbar\eta}+\frac{n_{\bq\nu}^{s} n_{\bq'\nu'}^{s'} \kappa_{m\bk+\bq+\bq’}}{\enk_{m\bk+\bq+\bq'}-\enk_{n\bk}-s\hbar\omega_{\bq\nu}-s'\hbar\omega_{\bq'\nu'}+i\hbar\eta}\right]\quad,
\end{align}
and to a Boltzmann-like collision integral for the electronic occupations,
which generalizes Eq.~\eqref{eq:Gamma_eph} to two-phonon processes:
\begin{align}\label{eq:Gamma_e2ph}
\Gamma_{n\bk}^{\rm e2ph} =
\frac{4\pi}{\hbar N_p^2}&\sum_{{m\bq\bq'\nu\nu'}} \sum_{s,s'=\pm} |g_{mn}^{\nu\nu'}(\bk,\bq,\bq')|^2\, n_{\bq\nu}^{s}n_{\bq'\nu'}^{s'} \\
&\times\Big[f_{m\bk+\bq+\bq'}\left(1-f_{n\bk}\right)\delta(\enk_{n\bk}-\enk_{m\bk+\bq+\bq'}+s\hbar\omega_{\bq\nu}+s'\hbar\omega_{\bq'\nu'}) \nonumber \\
&{}-\left(1-f_{m\bk+\bq+\bq'}\right)f_{n\bk}\,\delta(\enk_{n\bk}-\enk_{m\bk+\bq+\bq'}-s\hbar\omega_{\bq\nu}-s'\hbar\omega_{\bq'\nu'})\Big]\quad. \nonumber
\end{align}
Finally, the effective attractive interaction mediated by nonlinear EPI is given by
\begin{align}
    U&_{mn}^{\rm 2ph} (\bk,\bq+\bq')
    = \frac{2}{N_p}\sum_{\bq'\nu\nu'} |g_{mn}^{\nu\nu'}(\bk,\bq,\bq')|^2 \nonumber 
    \\ &\times\left[\frac{2\hbar(\omega_{\bq\nu}+\omega_{\bq'\nu'})(n_{\bq\nu}+n_{\bq'\nu'}+1)}{(\enk_{m\bk+\bq+\bq'}-\enk_{n\bk}+i\hbar\eta)^2-(\hbar\omega_{\bq\nu}+\hbar\omega_{\bq'\nu'})^2} 
    +\frac{2\hbar(\omega_{\bq\nu}-\omega_{\bq'\nu'})(n_{\bq'\nu'}-n_{\bq\nu})}{(\enk_{m\bk+\bq+\bq'}-\enk_{n\bk}+i\hbar\eta)^2-(\hbar\omega_{\bq\nu}-\hbar\omega_{\bq'\nu'})^2}\right] \label{eq:U_2ph}\quad.
\end{align}
\end{widetext}
In short, Eqs.~\eqref{eq:self_energy_2ph}-\eqref{eq:U_2ph} generalize the electron self energy, collision integrals, and effective interactions -- entering the definitions of the quantum kinetic equations,  
 Eqs.~\eqref{eq:f_eph}-\eqref{eq:sc_gap} -- to the case of nonlinear EPI. 

To validate these results, we show that Eq.~\eqref{eq:U_2ph} reproduces,
to leading order in the coupling,
the phonon-enhanced pairing interaction derived in Ref.~\cite{Kennes2017}
for a model Hamiltonian.
To this end, we consider a single electronic band,
a dispersionless (Einstein) phonon, $\omega_{\bq\nu}=\omega_0$,
and a constant nonlinear electron--phonon coupling,
$g^{\nu\nu'}_{mn}(\bk,\bq,\bq')=g_2$.
In this limit, Eq.~\eqref{eq:U_2ph} reduces to
\begin{align}
\label{eq:U_2ph_model}
    U^{\rm 2ph}({\bk,\bq})= &\frac{8\hbar\omega_0}{N_p}
(2n+1)\sum_{\bq}|{g_2}|^2 
\\
&\times\frac{1}{(\enk_{\bk+\bq}-\enk_{\bk}+i\hbar\eta)^2-4\hbar^2\omega_0^2}  \quad.\nonumber
\end{align}
where $n$ is the occupation number of the mode. 
For electrons at the Fermi surface, $\enk_{\bk+\bq}=\enk_{\bk}=E_F$,
Eq.~\eqref{eq:U_2ph_model} becomes real and reduces to
\begin{align}\label{eq:U_2ph_FS}
U^{\rm 2ph}=-\frac{2}{\hbar\omega_0}(2n+1) \left|g_2\right|^2\quad,
\end{align}
This interaction is attractive irrespective of $n$,
and its strength increases with the phonon occupation,
i.e., it can be enhanced by  driving the phonon population out of equilibrium.
For comparison, Ref.~\cite{Kennes2017} obtained
$U^{\rm 2ph}=-\hbar\omega_0(n+\frac{1}{2})(2\sqrt{1+2g}-1-\sqrt{1+4g})$,
where $g$ is the dimensionless quadratic coupling of Refs.~\cite{Kennes2017,HanKivelson2024}.
To second order in $g$, this expression becomes
$U^{\rm 2ph}=-\hbar\omega_0(n+\frac{1}{2})\,g^2$,
which coincides with Eq.~\eqref{eq:U_2ph_FS} upon identifying
$g=2g_2/(\hbar\omega_0)$.

\section{Limiting cases}\label{sec:limits}

In this section, we show that two well-established theoretical approaches for 
 the dynamics of superconductors can be retrieved
from Eqs.~\eqref{eq:f_eph}--\eqref{eq:sc_gap} as limiting cases.
In Sec.~\ref{sec:TD-BCS}, we recover the TD-BCS equations
in the collisionless limit,
whereas in Sec.~\ref{sec:TD-GL} we derive the TD-GL equation
for the order parameter.

\subsection{TD-BCS}\label{sec:TD-BCS}

The TD-BCS equations~\cite{Barankov2004,Yuzbashyan2006}
rest on the same premise as BCS theory~\cite{BardeenCooperScrieffer_1957}, namely,  the phonons are integrated out and replaced by an effective
instantaneous interaction between electrons.
In practice, this is achieved 
by means of the unitary Schrieffer--Wolff transformation~\cite{SchriefferWolff1966}, which recasts 
the coupled Hamiltonian of electrons and phonons, 
Eq.~\eqref{eq:H}, into 
 the reduced BCS Hamiltonian~\cite{BardeenCooperScrieffer_1957}:  
\begin{align}\label{eq:Ham_Hubbard}
    \hH &= \sum_{n\bk\sigma}\enk_{n\bk}\hcd_{n\bk\sigma}\hc_{n\bk\sigma}  \\ &+N_p^{-1}\sum_{mn\bk\bq}
    U_{mn}(\bk,\bq)
    \hcd_{m-\bk+\bq\downarrow}\hcd_{m\bk-\bq\uparrow}\hc_{n\bk\uparrow}\hc_{n-\bk\downarrow} \nonumber\quad,
\end{align} 
where $    U_{mn}(\bk,\bq)$ is the real-valued pairing interaction kernel: 
\begin{align}\label{eq:U_eff_ph_r} 
U_{mn}(\bk,\bq)
=&\sum_{\nu} \frac{2\hbar\omega_{\bq\nu}|g_{mn}^{\nu}(\bk,\bq)|^2}{(\enk_{m\bk+\bq}-\enk_{n\bk})^2-(\hbar\omega_{\bq\nu})^2}  \quad.  
\end{align} 
These expressions depend only on fermionic operators. 
Phonons act as a fixed bath which mediates pairing,  
however, 
they cannot exchange energy with the electrons.
The scattering processes that underpin collisions
-- such as, e.g.,  the absorption and emission of phonons -- 
are thus absent by construction. 
Correspondingly, the TD-BCS equations are inherently nondissipative, and they provide a collisionless description
of the ultrafast dynamics of superconductors.

The TD-BCS equations can be derived directly from the 
reduced BCS Hamiltonian, Eq.~\eqref{eq:Ham_Hubbard}, following a procedure similar to the one 
outlined in Sec.~\ref{sec:der}. 
They follow from Eq.~\eqref{eq:GF+GKBA}
by treating the pairing interaction of Eq.~\eqref{eq:Ham_Hubbard}
in the Hartree--Fock approximation. Namely, 
Eq.~\eqref{eq:GF+GKBA} is solved making use of the 
Hartree-Fock self-energy: 
\begin{align}
    \Sigma^{\rm HF}_{n\bk}(t) = \frac{i\hbar}{N_p}\sum_{m\bq}U_{mn}({\bk,\bq})\htau_3\mathcal{G}^{<}_{m\bk+\bq}(t,t)\htau_3\quad.
\end{align}
Since $\Sigma^{\rm HF}$ is local in time, it can be absorbed into the mean-field Hamiltonian of Eq.~\eqref{eq:GF+GKBA}, and the collision integral vanishes identically.
Proceeding as for the Fan--Migdal self-energy (see the SM~\cite{SM})
yields the TD-BCS equations: 
\begin{align}
\partial_tf_{n\bk}+\frac{2}{\hbar}{\rm Im}\left[\Delta_{n\bk}^*\kappa_{n\bk}\right]&=0\label{eq:td_bcs_f} \quad, \\
\partial_t \kappa_{n\bk} +\frac{2i}{\hbar}\tilde\enk_{n\bk}\kappa_{n\bk}+\frac{i}{\hbar}(1-2f_{n\bk})\Delta_{n\bk}&=0 \label{eq:td_bcs_d}\quad,
\end{align}
where $\tilde\enk_{n\bk} = \enk_{n\bk} + \Sigma_{n\bk}^{\rm HF}$, and 
the definition of the gap function $\Delta_{n\bk}$ remains identical to Eq.~\eqref{eq:sc_gap}. 
Equations~\eqref{eq:td_bcs_f} and \eqref{eq:td_bcs_d} are the ab initio 
TD-BCS equations. 
These expressions coincide with
Eqs.~\eqref{eq:f_eph}--\eqref{eq:sc_gap} provided that
(i) the collision integrals $\Gamma^{\rm eph}$ and $\Gamma^{\rm Cph}$ are set to zero; (ii) the energy renormalization arising from the self energy $\Sigma^{\rm FM}$ is replaced with $\Sigma^{\rm HF}$; (iii) only the real part of the pairing kernel $U_{mn}(\bk,\bq)$ is retained. 

To the best of our knowledge, the TD-BCS equations have not been solved
from first principles for real materials to date.
Earlier works have instead focused on model Hamiltonians,
such as the attractive Hubbard model~\cite{Sentef2016,Barankov2004,Yuzbashyan2006}.
The TD-BCS equations employed in these works are retrieved from 
Eqs.~\eqref{eq:td_bcs_f} and \eqref{eq:td_bcs_d} by assuming 
(i) a single band crossing the Fermi level and 
(ii) a pairing interaction that depends only on the transferred momentum,
$U_{mn}(\bk,\bq)\approx U_\bq$. 

\subsection{TD-GL}\label{sec:TD-GL}

TD-GL theory describes the dynamics of superconductors
solely in terms of the order parameter,
i.e., the superconducting gap $\Delta(t)$~\cite{AbrahamsTsuneto1966,SadeMelo1993}.
In contrast to Eqs.~\eqref{eq:f_eph}--\eqref{eq:sc_gap},
where the dynamics of the gap emerges from the time evolution of the pair amplitudes,
TD-GL theory eliminates the microscopic degrees of freedom,
namely, the pair amplitudes and the occupations,
on the basis of three assumptions:
(i) the order parameter is the slow variable of the system;
(ii) the pair amplitudes $\kappa_\bk$ are fast degrees of freedom,
which oscillate at the frequencies $2\enk_\bk/\hbar$; 
(iii) close to the transition temperature, the pair amplitudes are small, $|\kappa_\bk|\ll1$.
Under these assumptions, the gap obeys the TD-GL equation~\cite{SadeMelo1993,Machida2006,ChenLaw2024,SunMaciejko2025}
\begin{align}\label{eq:TD-GL}
\left[a+b|\Delta|^2+id\,\partial_t\right]\Delta=0\quad,
\end{align}
where the temperature-dependent coefficients $a$ and $b$ define the Landau free energy
$\mathcal{F}=a|\Delta|^2+\frac{b}{2}|\Delta|^4+\mathcal{O}(|\Delta|^6)$,
and $d$ sets the time scale of the order-parameter dynamics.
TD-GL theory thus constitutes a specific limit of the dynamics of superconductors. 
Below we show that Eq.~\eqref{eq:TD-GL}
is retrieved from Eqs.~\eqref{eq:f_eph}--\eqref{eq:sc_gap}
in the collisionless limit and 
by making use of assumptions (i)--(iii).

We retain the assumptions of Sec.~\ref{sec:TD-BCS}
and further consider a momentum-independent pairing interaction, $U_\bq\approx U$,
such that the gap is momentum-independent, $\Delta_\bk=\Delta$.
We first integrate Eqs.~\eqref{eq:td_bcs_f}-\eqref{eq:td_bcs_d}:
\begin{align}
\kappa_\bk(t)&=\kappa_\bk(t_0)e^{-2i\enk_\bk(t-t_0)/\hbar}\nonumber \\
&-\frac{i}{\hbar}\int_{t_0}^t dt' \Delta(t')(1-2f_\bk(t'))e^{-2i\enk_\bk(t-t')/\hbar}\label{eq:TD-GL_expansion}\quad,\\
f_\bk(t)&=f_\bk(t_0)-\frac{2}{\hbar}\int_{t_0}^tdt'  {\rm Im}\left[\Delta^*(t')\kappa_\bk(t')\right]\quad. \label{eq:TD-GL_expansion2}
\end{align}
To lowest order in $\Delta$, the occupation remains constant 
$f_\bk(t)=f_\bk$. Replacing   Eq.~\eqref{eq:TD-GL_expansion} into the gap equation $ \Delta = N_p^{-1}U \sum_\bk \kappa_\bk$, and omitting the zero-th order term which averages to zero,
we obtain the integral equation for the order parameter: 
\begin{align}
    \Delta (t) = -\frac{i}{\hbar N_p}U\sum_{\bk}(1-2f_{\bk})\int_{t_0}^tdt' \Delta(t')e^{-2i\enk_\bk(t-t')/\hbar} \label{eq:TD-GL_delta}.
\end{align}
We next expand the order parameter as $\Delta(t')= \Delta(t)-(t-t')\partial_t{\Delta}(t)$, and take the limit $t_0\rightarrow-\infty$. 
We obtain: 
\begin{align}
 [1+U\chi(0)]\Delta  =  -iU\partial_\omega\chi(\omega)|_{\omega=0}\partial_t{\Delta} \label{eq:TD-GL_1}\quad,
\end{align}
with the  susceptibility: 
\begin{align}
\chi(\omega)=\frac{1}{N_p}\sum_{\bk}\frac{1-2f_\bk}{2\enk_\bk-\hbar\omega-i\hbar\eta}\quad.
\end{align}
Equation~\eqref{eq:TD-GL_1} is the linearized form of Eq.~\eqref{eq:TD-GL},
with $a=1+U\chi(0)$ and $d=U\,\partial_\omega\chi(\omega)|_{\omega=0}$.
The nonlinear term $b|\Delta|^2\Delta$ follows from the next order
of Eq.~\eqref{eq:TD-GL_expansion2} in $\kappa_\bk$, as detailed in the SM~\cite{SM}.

\section{Discussion}\label{sec:discussion}

The quantum kinetic equations for superconductors introduced in Sec.~\ref{eq:eq}
are of general applicability and, 
depending on the initial conditions,
they can describe the ultrafast dynamics of superconductors  
starting either from their normal phase ($T\ge T_c$) or  from the superconducting phase ($T<T_c$).
Starting from the normal phase ($\kappa_{n\bk}=0$),
Eqs.~\eqref{eq:f_eph}--\eqref{eq:sc_gap} provide a route to investigate light-induced superconductivity from first principles.  
In the presence of a time-dependent perturbation (e.g., a pump pulse) the quantities that control pairing -- 
namely, the single-particle energies, the occupations, and the pairing interaction -- are modified. 
If these modifications render the normal state unstable,
finite pair amplitudes $\kappa_{n\bk}$ and a finite gap $\Delta_{n\bk}$ emerge in time,
and their growth can be evaluated  directly.

Starting from the superconducting state,
this formalism enables one to explore modification of 
the superconducting pairing and the order parameter 
as induced by photoexcitation. 
Photoexcitation may either suppress pairing,
e.g., through pair breaking by photoexcited quasiparticles,
or enhance it,
e.g., by redistributing quasiparticles away from the gap edge~\cite{Eliashberg1970}. 
For strong driving fields it can induce a phase transition to the normal state. 
In this case, the initial conditions for Eqs.~\eqref{eq:f_eph}-\eqref{eq:sc_gap} must specify, besides the occupations,
the pair amplitudes $\kappa_{n\bk}$ and the gap $\Delta_{n\bk}$ of the equilibrium superconducting state. 
This information is available from first principles,
for instance, through calculations based on the anisotropic Migdal--Eliashberg formalism \cite{Margine2013,Lee2023,Cucciari2024NbTi}
or from density-functional theory for superconductors~\cite{Pellegrini2024AbInitioMethods,OliveiraGross1988,Luders2005,Marques2005AbInitioSCDFTII,FloresLivas2020ConventionalHTS,Errea2015HighPressureH2S,Sanna2018AbInitioEliashberg,Sanna2020CombiningEliashbergDFT}, which has been widely used to investigate the equilibrium superconductivity properties in various materials system~\cite{Boeri2004,Errea2016,Boeri2008IronPnictides,Errea2020LanthanumHydride,Sanna2022NbSe2,Boeri2022Roadmap}.

The nonequilibrium dynamics of superconductors can be initiated by external fields that modify the electronic structure or the effective interactions responsible for Cooper pairing. One possibility to account for such effects consists in introducing the coupling to an electromagnetic field into the mean-field Hamiltonian entering Eq.~\eqref{eq:GF+GKBA}. 
In the dipole approximation and using the length gauge~\cite{pan2025ultrafast}, the coupling to the field 
can be expressed as $\hat{H}_{\rm e-light} =-e\sum_{mn\bk} \bra{\psi_{n\bk}} \hat {\bf r}\ket{\psi_{m\bk}}\cdot \bE(t)\hcd_{m\bk}\hc_{n\bk}$ , where $\bE(t)$ is the electric field of the pump pulse, $\hat {\bf r}$
the position operator, and $\ket{\psi_{n\bk}}$ a Bloch state. 
This coupling allows one to investigate the response of the superconducting state to electromagnetic excitation, including the redistribution of quasiparticles and the resulting modification of the superconducting order parameter.

Another possibility consists in modifying the electronic structure indirectly through the excitation of coherent phonons~\cite{Rini2007,ZhangXiong2025}. Infrared (IR)-active phonons, for instance, can be driven by resonant mid-infrared pulses, giving rise to a time-dependent lattice distortion $Q_{\rm IR}(t)$. Through the coupling of electrons to coherent phonons \cite{Caruso23,Emeis25,PanEmeis2025},
this distortion modifies the electronic band structure,
which can be accounted for by including
$\hat{H}_{\rm e-cph}=\sum_{mn\bk} g_{mn}^{\rm IR}(\bk,{\bf 0}) Q_{\rm IR}(t) \hcd_{m\bk}\hc_{n\bk}$ in the mean-field Hamiltonian in Eq.~\eqref{eq:GF+GKBA}, where $g^{\rm IR}$ is the electron-phonon matrix element arising 
from the driven IR-active mode.

Beyond modifications of the electronic band structure, external driving can also modify the effective pairing interaction itself. In particular, phonon modes coupled to electrons through nonlinear EPIs can generate an additional attractive interaction, as described by Eq.~\eqref{eq:U_2ph_model}. By selectively exciting such phonon modes, one may transiently modify the effective electron-electron attraction and potentially enhance Cooper pairing~\cite{Kennes2017,HanKivelson2024}. Within the present kinetic framework, this situation can be described by introducing a time-dependent, nonequilibrium phonon population $n_{\bq\nu}(t)$ into Eqs.~\eqref{eq:f_eph}-\eqref{eq:kappa_eph}. The resulting evolution of the anomalous density matrix then captures the feedback of the modified phonon population on the superconducting order parameter.

\section{Conclusions}\label{sec:conclusions}
We have introduced a quantum-kinetic
framework for  the ultrafast dynamics of  phonon-mediated superconductors. 
The key result of this study is a set of coupled equations of motion  
suitable for implementation in ab initio electronic structure codes, which captures the coupled dynamics of electronic occupations, Cooper pairs, and the superconducting gap in the
presence of EPIs. 
This result is obtained within the NEGF formalism, 
starting from
the Kadanoff-Baym equations and making use of  the GKBA and the Born-Markov approximation. 
We have further shown that several established descriptions of nonequilibrium superconductivity
emerge as limiting cases of our framework.
In particular, Eqs.~\eqref{eq:f_eph}--\eqref{eq:sc_gap} reduce to
(i) the TDBE in the normal phase, where $\kappa_{n\bk}=0$;
(ii) the TD-BCS equations in the collisionless limit; and
(iii) the TD-GL equation close to $T_c$. 

Overall, the quantum kinetic equations derived here open the way
to ab initio simulations of light-induced phase transitions in superconductors.
This will likely enable material-specific simulations of a broad range of phenomena,
including the light-induced melting of the superconducting order,
the transient enhancement or the emergence of superconductivity under photoexcitation. 

\section*{Acknowledgements}
We acknowledge funding from the Deutsche Forschungsgemeinschaft (projects No. 443988403, No. 562360571, and No. 499426961) and from the  European Union as part of the MSCA Doctoral Network
TIMES (Grant Agreement No. 101118915). 
We acknowledge fruitful discussions with M. Sentef and R. Margine.
\bibliography{references}

\onecolumngrid
\clearpage
\makeatletter
\frontmatter@init                     
\let\author\frontmatter@author        
\let\affiliation\SMaffiliation        
\let\email\SMemail
\def\maketitle{
  \let\SMlabel\label \def\label##1{}
  \frontmatter@maketitle
  \let\label\SMlabel
  \onecolumngrid}
\makeatother
\setcounter{section}{0}
\setcounter{equation}{0}
\setcounter{figure}{0}
\setcounter{table}{0}
\renewcommand{\thesection}{S\arabic{section}} 
\renewcommand{\thetable}{S\arabic{table}}  
\renewcommand{\thefigure}{S\arabic{figure}}
\renewcommand{\theequation}{S\arabic{equation}}
\renewcommand{\theHsection}{S\arabic{section}}   
\renewcommand{\theHequation}{S\arabic{equation}} 
\renewcommand{\theHfigure}{S\arabic{figure}}
\renewcommand{\theHtable}{S\arabic{table}}
\allowdisplaybreaks[1] 

\title{Supplemental Material: Quantum kinetic theory for the ultrafast dynamics of superconductors}

\author{Yiming Pan}
\email{pan@physik.uni-kiel.de}
\affiliation{Institute of Theoretical Physics and Astrophysics,
Kiel University, 24118 Kiel, Germany}
\affiliation{Institute of Physics, University of Rostock,
18059 Rostock, Germany}
\author{Fabio Caruso}
\email{fabio.caruso@uni-rostock.de}
\affiliation{Institute of Physics, University of Rostock,
18059 Rostock, Germany}

\maketitle


This Supplemental Material reports the step-by-step derivation of the quantum kinetic
equations for superconductors, Eqs.~(6)--(8) of the main text, and of the quartic
coefficient of the time-dependent Ginzburg--Landau (TD-GL) equation discussed in
Sec.~IV\,B of the main text.

The derivation is organized as follows. In Sec.~\ref{sec:negf_detail}, we specify the
lesser and greater components of the Nambu Green's function [Eq.~(13)] and their form
within the generalized Kadanoff--Baym ansatz (GKBA) [Eq.~(21)]. In Sec.~\ref{sec:I_coll}, these expressions are
employed to evaluate the collision integral on the right-hand side of the equation of
motion for the Nambu density matrix [Eq.~(20)]. The diagonal element of the collision integral in
Nambu space yields the equation of motion for the occupations, Eq.~(6), whereas its
off-diagonal element yields the equation of motion for the pair amplitudes, Eq.~(7).

\section{Details of NEGF and GBKA}\label{sec:negf_detail}
The contour-ordered Nambu Green's function $\mathcal{G}^C_{nn'\bk}(t,t')$ is defined in
Eq.~(13) of the main text. 
The lesser and greater Green's functions are obtained by placing
the two time arguments on opposite branches of the Keldysh contour, namely, $\mathcal{G}^C_{nn'\bk}(t,t') = \mathcal{G}^{<}_{nn'\bk}(t,t')$ when $t\in C_+$, $t'\in C_-$ and $\mathcal{G}^C_{nn'\bk}(t,t') = \mathcal{G}^{>}_{nn'\bk}(t,t')$ when $t\in C_-$ , $t'\in C_+$
\begin{align}
\mathcal{G}^{<}_{nn\bk}(t,t') =&\frac{i}{\hbar}
    \begin{pmatrix}
        \langle\hcd_{n\bk\uparrow}(t')\hc_{n\bk\uparrow}(t)\rangle & \langle\hc_{n-\bk\downarrow}(t')\hc_{n\bk\uparrow}(t)\rangle\\ 
        \langle\hcd_{n\bk\uparrow}(t')\hcd_{n-\bk\downarrow}(t)\rangle & \langle \hc_{n-\bk\downarrow}(t')\hcd_{n-\bk\downarrow}(t)\rangle 
    \end{pmatrix} \\
    \mathcal{G}^{>}_{nn\bk}(t,t') =&-\frac{i}{\hbar}
    \begin{pmatrix}
        \langle\hc_{n\bk\uparrow}(t)\hcd_{n\bk\uparrow}(t')\rangle & \langle\hc_{n\bk\uparrow}(t)\hc_{n-\bk\downarrow}(t')\rangle\\ 
        \langle\hcd_{n-\bk\downarrow}(t)\hcd_{n\bk\uparrow}(t')\rangle & \langle \hcd_{n-\bk\downarrow}(t)\hc_{n-\bk\downarrow}(t')\rangle \\
    \end{pmatrix}    
\end{align}

At equal times, these expressions reduce to
$\mathcal{G}^{<}_{nn\bk}(t,t)=i\hbar^{-1}\rho_{nn\bk}(t)$ and
$\mathcal{G}^{>}_{nn\bk}(t,t)=-i\hbar^{-1}[1-\rho_{nn\bk}(t)]$, where $\rho_{nn\bk}$ is
the Nambu density matrix of Eq.~(17), whose diagonal and off-diagonal elements are the
occupations $f_{n\bk}$ and the pair amplitudes $\kappa_{n\bk}$, respectively.

\subsection{Details of GKBA}\label{sec:GKBA}
The GKBA [Eq.~(21)] expresses the two-time Green's
functions through the density matrix $\rho_{nn\bk}(t)$.
For $t>t'$, GKBA is equivalent to solving $\left[i\hbar{\partial}_{t}\htau_0-{\bf H}_{\bk}\right]\bm{  \mathcal{G}}^{\substack{>\\<}}_{\bk}(t,t')= 0$, which gives: 
\begin{align}
    \mathcal{G}_{nn\bk}^<(t,t') = \frac{i}{\hbar}
    \begin{pmatrix}
        f_{n\bk\uparrow}(t')e^{-i\enk_{n\bk\uparrow}(t-t')/\hbar} & \kappa_{n\bk}(t')e^{-i\enk_{n\bk\uparrow}(t-t')/\hbar} \\ \kappa_{n\bk}^*(t') e^{i\enk_{n-\bk\downarrow}(t-t')/\hbar} & [1-f_{n-\bk\downarrow}(t')]e^{i\enk_{n-\bk\downarrow}(t-t')/\hbar}
    \end{pmatrix} \\
    \mathcal{G}_{nn\bk}^>(t,t') = -\frac{i}{\hbar}
    \begin{pmatrix}
    [1-f_{n\bk\uparrow}(t')]e^{-i\enk_{n\bk\uparrow}(t-t')/\hbar} & -\kappa_{n\bk}(t')e^{-i\enk_{n\bk\uparrow}(t-t')/\hbar}\\
    -\kappa_{n\bk}^*(t') e^{i\enk_{n-\bk\downarrow}(t-t')/\hbar} & f_{n-\bk\downarrow}(t')e^{i\enk_{n-\bk\downarrow}(t-t')/\hbar}
    \end{pmatrix}
\end{align}
For $t<t'$, it is equivalent to solving $\bm{  \mathcal{G}}^{\substack{>\\<}}_{\bk}(t,t')\left[-i\hbar\overleftarrow{\partial}_{t'}\htau_0-{\bf H}_{\bk}\right]=0$ which yields: 
\begin{align}
    \mathcal{G}_{nn\bk}^<(t,t') = \frac{i}{\hbar}
    \begin{pmatrix}
        f_{n\bk\uparrow}(t)e^{-i\enk_{n\bk\uparrow}(t-t')/\hbar} & \kappa_{n\bk}(t)e^{i\enk_{n-\bk\downarrow}(t-t')/\hbar} \\ \kappa_{n\bk}^*(t) e^{-i\enk_{n\bk\uparrow}(t-t')/\hbar} & [1-f_{n-\bk\downarrow}(t)]e^{i\enk_{n-\bk\downarrow}(t-t')/\hbar}
    \end{pmatrix} \\
    \mathcal{G}_{nn\bk}^>(t,t') = -\frac{i}{\hbar}
    \begin{pmatrix}
    [1-f_{n\bk\uparrow}(t)]e^{-i\enk_{n\bk\uparrow}(t-t')/\hbar} & -\kappa_{n\bk}(t)e^{i\enk_{n-\bk\downarrow}(t-t')/\hbar}\\
    -\kappa_{n\bk}^*(t) e^{-i\enk_{n\bk\uparrow}(t-t')/\hbar} & f_{n-\bk\downarrow}(t)e^{i\enk_{n-\bk\downarrow}(t-t')/\hbar}
    \end{pmatrix}
\end{align}
\section{Derivation of Collision Integrals}\label{sec:I_coll}
The right-hand side of Eq. (20) defines the collision integral:
\begin{align}
    {\bf I}_{\rm coll}
    = -&\int_{-\infty}^td\bar{t}\left[ \Sigma_{nn\bk}^>(t,\bar{t}) \mathcal{G}^{<}_{nn\bk}(\bar{t},t)- \Sigma_{nn\bk}^{<}(t,\bar{t}) \mathcal{G}^{>}_{nn\bk}(\bar{t},t) 
    +\mathcal{G}^{<}_{nn\bk}(t,\bar{t})\Sigma_{nn\bk}^{>}(\bar{t},t)
    - \mathcal{G}^{>}_{nn\bk}(t,\bar{t})\Sigma_{nn\bk}^{<}(\bar{t},t)
    \right] \label{eq:Icoll_matrix},
\end{align}
${\bf I}_{\rm coll}$ is $2\times 2$ matrix in Nambu space. The last two terms in the square brackets are the Hermitian conjugate of the first two. For sake of clarity, we report in the following the explicit evaluation of all terms. 
Its diagonal components correspond to the collision terms for the electronic population $f_{n\bk}$, and its off-diagonal elements correspond to the collision terms for the Cooper pair amplitude $\kappa_{n\bk}$. 
Since the self-energies considered here have no time-local component
(${\bm \Sigma}^{\delta}_{\bk}=0$), and since
$[{\bf H}_{\bk},{\bm \rho}_{\bk}]_{1,1}=0$ and
$[{\bf H}_{\bk},{\bm \rho}_{\bk}]_{1,2}=(\enk_{n\bk\uparrow}+\enk_{n-\bk\downarrow})\kappa_{n\bk}$,
the diagonal and off-diagonal elements of Eq.~(20) read:
\begin{align}
\partial_t f_{n\bk} &= \left[I_{\rm coll}\right]_{1,1}\equiv I_{f} \quad, \label{eq:eom_f_start}\\
\partial_t \kappa_{n\bk}+\frac{i}{\hbar}\left(\enk_{n\bk\uparrow}+\enk_{n-\bk\downarrow}\right)\kappa_{n\bk}
&= \left[I_{\rm coll}\right]_{1,2}\equiv I_{\kappa} \quad. \label{eq:eom_kappa_start}
\end{align}
The derivation thus redices to the evaluation of $I_f$ and $I_\kappa$.
\subsection{Linear electron-phonon coupling}
At linear order in the electron-phonon coupling and in the Fan-Migdal approximation, 
the four terms of the off-diagonal element of Eq.~\eqref{eq:Icoll_matrix} read:
\begin{align}
    \left[\int_{-\infty}^t d\bar{t} \Sigma_{nn\bk}^<(t,\bar{t})\mathcal{G}_{nn\bk}^{>}(\bar{t},t)\right]_{1,2} & \nonumber \\*
    = -\frac{1}{N_p\hbar^2}\sum_{m\bq\nu} |g_{mn}^\nu(\bk,\bq)|^2 &\left[ (n_{\bq\nu}+1) \int_{-\infty}^{t}  d\bar{t} f_{m\bk+\bq\uparrow}(\bar{t})\kappa_{n\bk}(\bar{t}) e^{i(\hbar\omega_{\bq\nu}-\enk_{m\bk+\bq\uparrow}-\enk_{n-\bk\downarrow})(t-\bar{t})/\hbar}\right.\nonumber \\
    +&(n_{\bq\nu}+1) \int_{-\infty}^{t}  d\bar{t} \kappa_{m\bk+\bq}(\bar{t})f_{n-\bk\downarrow}(\bar{t}) e^{i(\hbar\omega_{\bq\nu}-\enk_{m\bk+\bq\uparrow}-\enk_{n-\bk\downarrow})(t-\bar{t})/\hbar}\nonumber \nonumber \\
    +& n_{\bq\nu} \int_{-\infty}^{t}  d\bar{t} f_{m\bk+\bq\uparrow}(\bar{t})\kappa_{n\bk}(\bar{t}) e^{i(-\hbar\omega_{\bq\nu}-\enk_{m\bk+\bq\uparrow}-\enk_{n-\bk\downarrow})(t-\bar{t})/\hbar}\nonumber \nonumber \\
    +& \left. n_{\bq\nu} \int_{-\infty}^{t}  d\bar{t} \kappa_{m\bk+\bq}(\bar{t})f_{n-\bk\downarrow}(\bar{t}) e^{i(-\hbar\omega_{\bq\nu}-\enk_{m\bk+\bq\uparrow}-\enk_{n-\bk\downarrow})(t-\bar{t})/\hbar}\right] \label{eq:kappa_coll_1}
\end{align}
\begin{align}
   \left[\int_{-\infty}^t d\bar{t} \Sigma_{nn\bk}^>(t,\bar{t})\mathcal{G}_{nn\bk}^{<}(\bar{t},t)\right]_{1,2} & \nonumber \\*
   = \frac{1}{N_p\hbar^2}\sum_{m\bq\nu} |g_{mn}^\nu(\bk,\bq)|^2 &\left[ (n_{\bq\nu}+1) \int_{-\infty}^{t}  d\bar{t} [1-f_{m\bk+\bq\uparrow}(\bar{t})]\kappa_{n\bk}(\bar{t}) e^{i(-\hbar\omega_{\bq\nu}-\enk_{m\bk+\bq\uparrow}-\enk_{n-\bk\downarrow})(t-\bar{t})/\hbar}\right.\nonumber \\
    +&(n_{\bq\nu}+1) \int_{-\infty}^{t}  d\bar{t} \kappa_{m\bk+\bq}(\bar{t})[1-f_{n-\bk\downarrow}](\bar{t}) e^{i(-\hbar\omega_{\bq\nu}-\enk_{m\bk+\bq\uparrow}-\enk_{n-\bk\downarrow})(t-\bar{t})/\hbar}\nonumber \nonumber \\
    +& n_{\bq\nu} \int_{-\infty}^{t}  d\bar{t} [1-f_{m\bk+\bq\uparrow}(\bar{t})]\kappa_{n\bk}(\bar{t}) e^{i(\hbar\omega_{\bq\nu}-\enk_{m\bk+\bq\uparrow}-\enk_{n-\bk\downarrow})(t-\bar{t})/\hbar}\nonumber \nonumber \\
    +& \left. n_{\bq\nu} \int_{-\infty}^{t}  d\bar{t} \kappa_{m\bk+\bq}(\bar{t})[1-f_{n-\bk\downarrow}(\bar{t})] e^{i(\hbar\omega_{\bq\nu}-\enk_{m\bk+\bq\uparrow}-\enk_{n-\bk\downarrow})(t-\bar{t})/\hbar}\right] 
    \label{eq:kappa_coll_2}
\end{align}
\begin{align}
    \left[\int_{-\infty}^t d\bar{t} \mathcal{G}_{nn\bk}^{>}(t,\bar{t})\Sigma_{nn\bk}^<(\bar{t},t)\right]_{1,2} & \nonumber \\*
= -\frac{1}{N_p\hbar^2}\sum_{m\bq\nu} |g_{mn\nu}(\bk,\bq)|^2 &\left[ (n_{\bq\nu}+1) \int_{-\infty}^{t}  d\bar{t} [1-f_{n\bk\uparrow}(\bar{t})]\kappa_{m\bk+\bq}(\bar{t}) e^{-i(\hbar\omega_{\bq\nu}+\enk_{n\bk\uparrow}+\enk_{m-\bk-\bq\downarrow})(t-\bar{t})/\hbar}\right.\nonumber \\
+&(n_{\bq\nu}+1) \int_{-\infty}^{t}  d\bar{t}\kappa_{n\bk}(\bar{t})[1-f_{m-\bk-\bq\downarrow}(\bar{t})]e^{-i(\hbar\omega_{\bq\nu}+\enk_{n\bk\uparrow}+\enk_{m-\bk-\bq\downarrow})(t-\bar{t})/\hbar} \nonumber \\
+&n_{\bq\nu} \int_{-\infty}^{t}  d\bar{t} [1-f_{n\bk\uparrow}(\bar{t})]\kappa_{m\bk+\bq}(\bar{t}) e^{i(\hbar\omega_{\bq\nu}-\enk_{n\bk\uparrow}-\enk_{m-\bk-\bq\downarrow})(t-\bar{t})/\hbar} \nonumber \\
+&\left. n_{\bq\nu} \int_{-\infty}^{t}  d\bar{t}\kappa_{n\bk}(\bar{t})[1-f_{m-\bk-\bq\downarrow}(\bar{t})]e^{i(\hbar\omega_{\bq\nu}-\enk_{n\bk\uparrow}-\enk_{m-\bk-\bq\downarrow})(t-\bar{t})/\hbar}
\label{eq:kappa_coll_3}
\right]
\end{align}
\begin{align}
    \left[\int_{-\infty}^t d\bar{t} \mathcal{G}_{nn\bk}^{<}(t,\bar{t})\Sigma_{nn\bk}^>(\bar{t},t)\right]_{1,2} & \nonumber \\*
= \frac{1}{N_p\hbar^2}\sum_{m\bq\nu} |g_{mn}^{\nu}(\bk,\bq)|^2 &\left[ (n_{\bq\nu}+1) \int_{-\infty}^{t}  d\bar{t} f_{n\bk\uparrow}(\bar{t})\kappa_{m\bk+\bq}(\bar{t}) e^{i(\hbar\omega_{\bq\nu}-\enk_{n\bk\uparrow}-\enk_{m-\bk-\bq\downarrow})(t-\bar{t})/\hbar}\right.\nonumber \\
+&(n_{\bq\nu}+1) \int_{-\infty}^{t}  d\bar{t}\kappa_{n\bk}(\bar{t})f_{m-\bk-\bq\downarrow}(\bar{t})e^{i(\hbar\omega_{\bq\nu}-\enk_{n\bk\uparrow}-\enk_{m-\bk-\bq\downarrow})(t-\bar{t})/\hbar} \nonumber \\
+&n_{\bq\nu} \int_{-\infty}^{t}  d\bar{t}f_{n\bk\uparrow}(\bar{t})\kappa_{m\bk+\bq}(\bar{t}) e^{-i(\hbar\omega_{\bq\nu}+\enk_{n\bk\uparrow}+\enk_{m-\bk-\bq\downarrow})(t-\bar{t})/\hbar} \nonumber \\
+&\left. n_{\bq\nu} \int_{-\infty}^{t}  d\bar{t}\kappa_{n\bk}(\bar{t})f_{m-\bk-\bq\downarrow}(\bar{t})e^{-i(\hbar\omega_{\bq\nu}+\enk_{n\bk\uparrow}+\enk_{m-\bk-\bq\downarrow})(t-\bar{t})/\hbar}\right]
\label{eq:kappa_coll_4}
\end{align}
In the Markov approximation, the time dependence of electronic occupations $f$ and pair amplitudes $\kappa$ entering the integrals above 
are approximated by the homogeneous solutions of Eqs.~\eqref{eq:eom_f_start} and \eqref{eq:eom_kappa_start}: 
%
\begin{align}
f_{n\bk}(\bar{t})&= f_{n\bk}(t)\\
  \kappa_{n\bk}(\bar{t})&=  \kappa_{n\bk}(t)e^{-i(\enk_{n\bk\uparrow}+\enk_{n-\bk\downarrow})(\bar{t}-t)/\hbar}
\end{align}
The time integrals are evaluated via
$\int_{-\infty}^td\bar{t}\, e^{iE(t-\bar{t})/\hbar}=i\hbar/(E+i\hbar\eta)$. The result
separates into terms proportional to $\kappa_{n\bk}$ and to $\kappa_{m\bk+\bq}$,
$I_{\kappa} = I^1_{\kappa}+I^2_{\kappa}$. The former yield:
\begin{align}
   I^1_{\kappa} = -\frac{1}{N_p\hbar^2}\sum_{m\bq\nu}|g_{mn}^{\nu}(\bk,\bq)|^2&\left[(n_{\bq\nu}+1)f_{m\bk+\bq\uparrow}\frac{i\hbar}{\enk_{n\bk\uparrow}-\enk_{m\bk+\bq\uparrow}+\hbar\omega_{\bq\nu}+i\hbar\eta} \right.\nonumber \\
   &+n_{\bq\nu}f_{m\bk+\bq\uparrow}\frac{i\hbar}{\enk_{n\bk\uparrow}-\enk_{m\bk+\bq\uparrow}-\hbar\omega_{\bq\nu}+i\hbar\eta} \nonumber \\
   &+(n_{\bq\nu}+1)(1-f_{m\bk+\bq\uparrow})\frac{i\hbar}{\enk_{n\bk\uparrow}-\enk_{m\bk+\bq\uparrow}-\hbar\omega_{\bq\nu}+i\hbar\eta}\nonumber \\
   &+n_{\bq\nu}(1-f_{m\bk+\bq\uparrow})\frac{i\hbar}{\enk_{n\bk\uparrow}-\enk_{m\bk+\bq\uparrow} +\hbar\omega_{\bq\nu}+i\hbar\eta}\nonumber \\
   &+(n_{\bq\nu}+1)(1-f_{m-(\bk+\bq)\downarrow})\frac{i\hbar}{\enk_{n-\bk\downarrow}-\enk_{m-(\bk+\bq)\downarrow}-\hbar\omega_{\bq\nu}+i\hbar\eta} \nonumber \\
   &+n_{\bq\nu}(1-f_{m-(\bk+\bq)\downarrow})\frac{i\hbar}{\enk_{n-\bk\downarrow}-\enk_{m-(\bk+\bq)\downarrow}+\hbar\omega_{\bq\nu}+i\hbar\eta} \nonumber \\
   &+(n_{\bq\nu}+1)f_{m-(\bk+\bq)\downarrow}\frac{i\hbar}{\enk_{n-\bk\downarrow}-\enk_{m-(\bk+\bq)\downarrow}+\hbar\omega_{\bq\nu}+i\hbar\eta} \nonumber \\
   &\left.+n_{\bq\nu}f_{m-(\bk+\bq)\downarrow}\frac{i\hbar}{\enk_{n-\bk\downarrow}-\enk_{m-(\bk+\bq)\downarrow}-\hbar\omega_{\bq\nu}+i\hbar\eta}\right]\kappa_{n\bk} \nonumber \\
 =-\frac{i}{N_p^2\hbar}\sum_{m\bq\nu}|g_{mn}^{\nu}(\bk,\bq)|^2&   \left[\frac{n_{\bq\nu}+f_{m\bk+\bq\uparrow}}{\enk_{n\bk\uparrow}-\enk_{m\bk+\bq\uparrow}+\hbar\omega_{\bq\nu}+i\hbar\eta}+\frac{n_{\bq\nu}+1-f_{m\bk+\bq\uparrow}}{\enk_{n\bk\uparrow}-\enk_{m\bk+\bq\uparrow}-\hbar\omega_{\bq\nu}+i\hbar\eta}\right. \nonumber \\
 &\left.+\frac{n_{\bq\nu}+f_{m-(\bk+\bq)\downarrow}}{\enk_{n-\bk\downarrow}-\enk_{m-(\bk+\bq)\downarrow}+\hbar\omega_{\bq\nu}+i\hbar\eta}+\frac{n_{\bq\nu}+1-f_{m-(\bk+\bq)\downarrow}}{\enk_{n-\bk\downarrow}-\enk_{m-(\bk+\bq)\downarrow}-\hbar\omega_{\bq\nu}+i\hbar\eta} \right]\kappa_{n\bk} \nonumber \\
 =-\frac{i}{\hbar}\left[\Sigma^{\rm FM}_{n\bk\uparrow}+\Sigma^{\rm FM}_{n-\bk\downarrow}\right]\kappa_{n\bk} \label{eq:I_kappa_1},
\end{align}
where the Fan-Migdal self energy is defined as in Eq.~(12) of the main text. By further making use of the time-reversal symmetry, one can obtain the energy renormalization $\tilde {\varepsilon}_{n\bk}$ of Eq.~(7).
We next compute $I_{\kappa}^2$ by collecting all terms proportional to $\kappa_{m\bk+\bq}$
\begin{align}
   I^2_{\kappa} = -\frac{1}{N_p\hbar^2}\sum_{m\bq\nu}|g_{mn}^{\nu}(\bk,\bq)|^2& \left[(n_{\bq\nu}+1)f_{n-\bk\downarrow} \frac{i\hbar}{\enk_{m-(\bk+\bq)\downarrow}-\enk_{n-\bk\downarrow}+\hbar\omega_{\bq\nu}+i\hbar\eta}\right. \nonumber \\
   &+ n_{\bq\nu}f_{n-\bk\downarrow} \frac{i\hbar}{\enk_{m-(\bk+\bq)\downarrow}-\enk_{n-\bk\downarrow}-\hbar\omega_{\bq\nu}+i\hbar\eta}\nonumber \\
   &+(n_{\bq\nu}+1)(1-f_{n-\bk\downarrow})\frac{i\hbar}{\enk_{m-(\bk+\bq)\downarrow}-\enk_{n-\bk\downarrow}-\hbar\omega_{\bq\nu}+i\hbar\eta} \nonumber \\
   &+n_{\bq\nu}(1-f_{n-\bk\downarrow})\frac{i\hbar}{\enk_{m-(\bk+\bq)\downarrow}-\enk_{n-\bk\downarrow}+\hbar\omega_{\bq\nu}+i\hbar\eta}  \nonumber \\
   &+(n_{\bq\nu}+1)(1-f_{n\bk\uparrow}) \frac{i\hbar}{\enk_{m\bk+\bq\uparrow}-\enk_{n\bk\uparrow}-\hbar\omega_{\bq\nu}+i\hbar\eta} \nonumber \\
   &+ n_{\bq\nu}(1-f_{n\bk\uparrow}) \frac{i\hbar}{\enk_{m\bk+\bq\uparrow}-\enk_{n\bk\uparrow}+\hbar\omega_{\bq\nu}+i\hbar\eta} \nonumber \\
   &+ (n_{\bq\nu}+1)f_{n\bk\uparrow} \frac{i\hbar}{\enk_{m\bk+\bq\uparrow}-\enk_{n\bk\uparrow}+\hbar\omega_{\bq\nu}+i\hbar\eta} \nonumber \\
   &+\left. n_{\bq\nu}f_{n\bk\uparrow}\frac{i\hbar}{\enk_{m\bk+\bq\uparrow}-\enk_{n\bk\uparrow}-\hbar\omega_{\bq\nu}+i\hbar\eta}\right]\kappa_{m\bk+\bq}   \nonumber \\
=-\frac{i}{N_p\hbar}\sum_{m\bq\nu}|g_{mn}^{\nu}(\bk,\bq)|^2&\left[\frac{n_{\bq\nu}+f_{n-\bk\downarrow}}{\enk_{m-(\bk+\bq)\downarrow}-\enk_{n-\bk\downarrow}+\hbar\omega_{\bq\nu}+i\hbar\eta}+\frac{n_{\bq\nu}+1-f_{n-\bk\downarrow}}{\enk_{m-(\bk+\bq)\downarrow}-\enk_{n-\bk\downarrow}-\hbar\omega_{\bq\nu}+i\hbar\eta}\right.\nonumber \\
&\left.+\frac{n_{\bq\nu}+f_{n\bk\uparrow}}{\enk_{m\bk+\bq\uparrow}-\enk_{n\bk\uparrow}+\hbar\omega_{\bq\nu}+i\hbar\eta}+\frac{n_{\bq\nu}+1-f_{n\bk\uparrow}}{\enk_{m\bk+\bq\uparrow}-\enk_{n\bk\uparrow}-\hbar\omega_{\bq\nu}+i\hbar\eta}\right]\kappa_{m\bk+\bq}    \label{eq:I_kappa_2.1}.
\end{align}
In order to see how effective attraction emerges from Eq.~\eqref{eq:I_kappa_2.1}, we make the replacement $n+1-f=(n+1/2)+(1/2-f) $ and $n+f=(n+1/2)-(1/2-f)$, the result is
\begin{align}
   I^2_{\kappa} = -\frac{i}{N_p\hbar}\sum_{m\bq\nu}|g_{mn}^{\nu}(\bk,\bq)|^2&  \left[\left(\frac{1}{2}-f_{n-\bk\downarrow}\right)\left(\frac{1}{\enk_{m-(\bk+\bq)\downarrow}-\enk_{n-\bk\downarrow}-\hbar\omega_{\bq\nu}+i\hbar\eta}-\frac{1}{\enk_{m-(\bk+\bq)\downarrow}-\enk_{n-\bk\downarrow}+\hbar\omega_{\bq\nu}+i\hbar\eta}\right) \right.\nonumber \\
   &+\left(\frac{1}{2}+n_{\bq\nu}\right)\left(\frac{1}{\enk_{m-(\bk+\bq)\downarrow}-\enk_{n-\bk\downarrow}-\hbar\omega_{\bq\nu}+i\hbar\eta}+\frac{1}{\enk_{m-(\bk+\bq)\downarrow}-\enk_{n-\bk\downarrow}+\hbar\omega_{\bq\nu}+i\hbar\eta}\right)  \nonumber \\
   &+\left(\frac{1}{2}-f_{n\bk\uparrow}\right)\left(\frac{1}{\enk_{m\bk+\bq\uparrow}-\enk_{n\bk\uparrow}-\hbar\omega_{\bq\nu}+i\hbar\eta}-\frac{1}{\enk_{m\bk+\bq\uparrow}-\enk_{n\bk\uparrow}+\hbar\omega_{\bq\nu}+i\hbar\eta}\right) \nonumber \\
   &\left. +\left(\frac{1}{2}+n_{\bq\nu}\right)\left(\frac{1}{\enk_{m\bk+\bq\uparrow}-\enk_{n\bk\uparrow}-\hbar\omega_{\bq\nu}+i\hbar\eta}+\frac{1}{\enk_{m\bk+\bq\uparrow}-\enk_{n\bk\uparrow}+\hbar\omega_{\bq\nu}+i\hbar\eta}\right) \right]\kappa_{m\bk+\bq}  \label{eq:I_kappa_2.2}.  
\end{align}
Making use of the time-reversal symmetry $\enk_{n\bk\uparrow}=\enk_{n-\bk\downarrow}$
\begin{align}
I^2_{\kappa} = &-\frac{i}{N_p\hbar}\sum_{m\bq\nu}|g_{mn}^{\nu}(\bk,\bq)|^2   \frac{2\hbar\omega_{\bq\nu}(1-f_{n\bk\uparrow}-f_{n-\bk\downarrow})\kappa_{m\bk+\bq}}{(\enk_{m\bk+\bq}-\enk_{n\bk}+i\hbar\eta)^2-(\hbar\omega_{\bq\nu})^2} \nonumber \\ 
&-\frac{i}{N_p\hbar}\sum_{m\bq\nu}|g_{mn}^{\nu}(\bk,\bq)|^2 (2n_{\bq\nu}+1)\left(\frac{\kappa_{m\bk+\bq}}{\enk_{m\bk+\bq}-\enk_{n\bk}-\hbar\omega_{\bq\nu}+i\hbar\eta}+\frac{\kappa_{m\bk+\bq}}{\enk_{m\bk+\bq}-\enk_{n\bk}+\hbar\omega_{\bq\nu}+i\hbar\eta}\right) \nonumber \\
=& -\frac{i}{\hbar}\Delta_{n\bk}(1-f_{n\bk\uparrow}-f_{n-\bk\downarrow}) + \Gamma^{\rm Cph}_{n\bk}\label{eq:I_kappa_2.3}.
\end{align}
The first term contains the pairing interaction $U_{mn}(\bk,\bq)$ of Eq.~(9) and the
gap function of Eq.~(8), and the second term is the collision integral
$\Gamma^{\rm Cph}_{n\bk}$ of Eq.~(11). Inserting $I_{\kappa} = I^1_{\kappa}+I^2_{\kappa}$
into Eq.~\eqref{eq:eom_kappa_start}, we recover Eq.~(7) of the main text:
\begin{align}
    \partial_{t}\kappa_{n\bk} +\frac{2i}{\hbar}(\enk_{n\bk}+\Sigma_{n\bk}^{\rm FM})\kappa_{n\bk}+\frac{i}{\hbar}\Delta_{n\bk}(1-f_{n\bk\uparrow}-f_{n-\bk\downarrow})=\Gamma_{n\bk}^{\rm Cph}
\end{align}
Next we compute the diagonal elements of the collision integrals. This quantity is real-valued and hence only the first two terms in Eq.~\eqref{eq:Icoll_matrix} are needed:
\begin{align}
 \left[\int_{-\infty}^t d\bar{t} \Sigma_{nn\bk}^<(t,\bar{t})\mathcal{G}_{nn\bk}^{>}(\bar{t},t)\right]_{1,1} & \nonumber \\*
    =\frac{1}{N_p\hbar^2} \sum_{m\bq\nu}  |g_{mn}^{\nu}(\bk,\bq)|^2 &\left[(n_{\bq\nu}+1) \int_{-\infty}^{t}d\bar{t}f_{m\bk+\bq\uparrow}(\bar{t})\left(1-f_{n\bk\uparrow}(\bar{t})\right)e^{i(\hbar\omega_{\bq\nu}-\enk_{m\bk+\bq\uparrow}+\enk_{n\bk\uparrow})(t-\bar{t})/\hbar} \right.\nonumber \\
 +& (n_{\bq\nu}+1)\int_{-\infty}^{t}d\bar{t} \kappa_{m\bk+\bq}(\bar{t}) \kappa_{n\bk}^*(\bar{t})e^{i(\hbar\omega_{\bq\nu}-\enk_{m\bk+\bq\uparrow}+\enk_{n\bk\uparrow})(t-\bar{t})/\hbar}  \nonumber \\
+&n_{\bq\nu} \int_{-\infty}^{t}d\bar{t}f_{m\bk+\bq\uparrow}(\bar{t})\left(1-f_{n\bk\uparrow}(\bar{t})\right)e^{i(-\hbar\omega_{\bq\nu}-\enk_{m\bk+\bq\uparrow}+\enk_{n\bk\uparrow})(t-\bar{t})/\hbar} \nonumber \\
+&\left.n_{\bq\nu}\int_{-\infty}^{t}d\bar{t}\kappa_{m\bk+\bq}(\bar{t})\kappa^*_{n\bk}(\bar{t}) e^{i(-\hbar\omega_{\bq\nu}-\enk_{m\bk+\bq\uparrow}+\enk_{n\bk\uparrow})(t-\bar{t})/\hbar}  \right] \label{Eq:f_coll_1}
\end{align}
and 
\begin{align}
 \left[\int_{-\infty}^t d\bar{t} \Sigma_{nn\bk}^>(t,\bar{t})\mathcal{G}_{nn\bk}^{<}(\bar{t},t)\right]_{1,1} & \nonumber \\*
    = \frac{1}{N_p\hbar^2}\sum_{m\bq\nu}  |g_{mn}^{\nu}(\bk,\bq)|^2 &\left[(n_{\bq\nu}+1) \int_{-\infty}^{t}d\bar{t}\left(1-f_{m\bk+\bq\uparrow}(\bar{t})\right)f_{n\bk\uparrow}(\bar{t})e^{i(-\hbar\omega_{\bq\nu}-\enk_{m\bk+\bq\uparrow}+\enk_{n\bk\uparrow})(t-\bar{t})/\hbar} \right.\nonumber \\
 +&(n_{\bq\nu}+1) \int_{-\infty}^{t}d\bar{t} \kappa_{m\bk+\bq}(\bar{t})\kappa_{n\bk}^*(\bar{t}) e^{i(-\hbar\omega_{\bq\nu}-\enk_{m\bk+\bq\uparrow}+\enk_{n\bk\uparrow})(t-\bar{t})/\hbar} \nonumber \\
 +&n_{\bq\nu}\int_{-\infty}^{t}d\bar{t} \left(1-f_{m\bk+\bq\uparrow}(\bar{t})\right)f_{n\bk\uparrow}(\bar{t})e^{i(\hbar\omega_{\bq\nu}-\enk_{m\bk+\bq\uparrow}+\enk_{n\bk\uparrow})(t-\bar{t})/\hbar}  \nonumber \\
 +&\left.n_{\bq\nu}\int_{-\infty}^{t}d\bar{t} \kappa_{m\bk+\bq}(\bar{t})\kappa_{n\bk}^*(\bar{t})e^{i(\hbar\omega_{\bq\nu}-\enk_{m\bk+\bq\uparrow}+\enk_{n\bk\uparrow})(t-\bar{t})/\hbar} \label{Eq:f_coll_2}\right]
\end{align}
With the Markov approximation, we obtain: 
\begin{align}
    I_{f}={2\rm Re}& \left[ \left(\int_{-\infty}^t d\bar{t} \Sigma_{nn\bk}^<(t,\bar{t})\mathcal{G}_{nn\bk}^{>}(\bar{t},t)\right)_{1,1}-\left(\int_{-\infty}^t d\bar{t} \Sigma_{nn\bk}^>(t,\bar{t})\mathcal{G}_{nn\bk}^{<}(\bar{t},t)\right)_{1,1} \right] \nonumber \\
    =\frac{2}{N_p\hbar^2}\sum_{m\bq\nu}|g_{mn}^{\nu}(\bk,\bq)|^2 & \left[(n_{\bq\nu}+1)f_{m\bk+\bq\uparrow} (1-f_{n\bk\uparrow}) {\rm Re}\left[\frac{i\hbar}{\enk_{n\bk\uparrow}-\enk_{m\bk+\bq\uparrow}+\hbar\omega_{\bq\nu}+i\hbar\eta}\right] \right. \nonumber \\
    &+n_{\bq\nu}f_{m\bk+\bq\uparrow}(1-f_{n\bk\uparrow}) {\rm Re}\left[\frac{i\hbar}{\enk_{n\bk\uparrow}-\enk_{m\bk+\bq\uparrow}-\hbar\omega_{\bq\nu}+i\hbar\eta}\right] \nonumber \\
    &-(n_{\bq\nu}+1)(1-f_{m\bk+\bq\uparrow})f_{n\bk\uparrow} {\rm Re}\left[\frac{i\hbar}{\enk_{n\bk\uparrow}-\enk_{m\bk+\bq\uparrow}-\hbar\omega_{\bq\nu}+i\hbar\eta}\right] \nonumber \\
    &- n_{\bq\nu}(1-f_{m\bk+\bq\uparrow})f_{n\bk\uparrow} {\rm Re}\left[\frac{i\hbar}{\enk_{n\bk\uparrow}-\enk_{m\bk+\bq\uparrow}+\hbar\omega_{\bq\nu}+i\hbar\eta}\right]\nonumber \\
    &+(n_{\bq\nu}+1) {\rm Re}\left[\frac{i\hbar\kappa_{m\bk+\bq} \kappa^*_{n\bk}}{\enk_{m-(\bk+\bq)\downarrow}-\enk_{n-\bk\downarrow}+\hbar\omega_{\bq\nu}+i\hbar\eta}\right] \nonumber \\
    &+ n_{\bq\nu} {\rm Re}\left[\frac{i\hbar\kappa_{m\bk+\bq} \kappa^*_{n\bk}}{\enk_{m-(\bk+\bq)\downarrow}-\enk_{n-\bk\downarrow}-\hbar\omega_{\bq\nu}+i\hbar\eta}\right] \nonumber \\
    &-(n_{\bq\nu}+1)   {\rm Re}\left[\frac{i\hbar\kappa_{m\bk+\bq}\kappa_{n\bk}^*}{\enk_{m-(\bk+\bq)\downarrow}-\enk_{n-\bk\downarrow}-\hbar\omega_{\bq\nu}+i\hbar\eta}\right]\nonumber \\
    &\left.-n_{\bq\nu} {\rm Re}\left[\frac{i\hbar\kappa_{m\bk+\bq}\kappa^*_{n\bk}}{\enk_{m-(\bk+\bq)\downarrow}-\enk_{n-\bk\downarrow}+\hbar\omega_{\bq\nu}+i\hbar\eta}\right] \right] \nonumber \\
  =\frac{2\pi}{N_p\hbar}\sum_{m\bq\nu}|g_{mn}^{\nu}(\bk,\bq)|^2 & \left[(n_{\bq\nu}+1)f_{m\bk+\bq\uparrow} (1-f_{n\bk\uparrow}) \delta(\enk_{n\bk\uparrow}-\enk_{m\bk+\bq\uparrow}+\hbar\omega_{\bq\nu}) \right. \nonumber \\
  &+n_{\bq\nu}f_{m\bk+\bq\uparrow}(1-f_{n\bk\uparrow}) \delta(\enk_{n\bk\uparrow}-\enk_{m\bk+\bq\uparrow}-\hbar\omega_{\bq\nu}) \nonumber \\
  &-(n_{\bq\nu}+1)(1-f_{m\bk+\bq\uparrow})f_{n\bk\uparrow} \delta(\enk_{n\bk\uparrow}-\enk_{m\bk+\bq\uparrow}-\hbar\omega_{\bq\nu}) \nonumber \\
  &\left.- n_{\bq\nu}(1-f_{m\bk+\bq\uparrow})f_{n\bk\uparrow} \delta(\enk_{n\bk\uparrow}-\enk_{m\bk+\bq\uparrow}+\hbar\omega_{\bq\nu}) \right] \nonumber \\    
  -\frac{2}{N_p\hbar}\sum_{m\bq\nu}|g_{mn}^{\nu}(\bk,\bq)|^2 &  {\rm Im} \left[\frac{\kappa_{m\bk+\bq}\kappa^*_{n\bk}}{{\enk_{m-(\bk+\bq)\downarrow}-\enk_{n-\bk\downarrow}+\hbar\omega_{\bq\nu}+i\hbar\eta}}-\frac{\kappa_{m\bk+\bq}\kappa^*_{n\bk}}{{\enk_{m-(\bk+\bq)\downarrow}-\enk_{n-\bk\downarrow}-\hbar\omega_{\bq\nu}+i\hbar\eta}}\right] \nonumber \\
  =\Gamma_{n\bk}^{\rm eph}+\frac{2}{\hbar}{\rm Im}\left[\Delta_{n\bk}\kappa^*_{n\bk}\right]\nonumber \\
  =\Gamma_{n\bk}^{\rm eph}-\frac{2}{\hbar}{\rm Im}\left[\Delta^*_{n\bk}\kappa_{n\bk}\right]
  \label{eq:I_f_1}.
\end{align}
Inserting Eq.~\eqref{eq:I_f_1} into Eq.~\eqref{eq:eom_f_start} recovers Eq.~(6) of the main text.

\subsection{Nonlinear electron-phonon coupling}
The derivation of the collision integral in the case of nonlinear electron-phonon coupling are similar to the case of linear electron-phonon coupling. The self energy in Eq.~\eqref{eq:Icoll_matrix} is now given by Eq. (26) of the main text.  Starting from the off-diagonal elements of the collision integrals, the four contributing terms read
\begin{align}
&\left[\int_{-\infty}^t d\bar{t} \Sigma_{nn\bk}^<(t,\bar{t})\mathcal{G}_{nn\bk}^{>}(\bar{t},t)\right]_{1,2} = -\frac{2}{N_p^2\hbar^2}\sum_{m\bq\bq'\nu\nu'} \sum_{s,s'=\pm1}|g_{mn}^{\nu\nu'}(\bk,\bq,\bq')|^2  \times \nonumber \\
&\left[n^{s}_{\bq\nu}n^{s'}_{\bq'\nu'}\int_{-\infty}^t d\bar{t} f_{m\bk+\bq+\bq'\uparrow}(\bar{t})\kappa_{n\bk}(\bar{t}) e^{i(s\hbar\omega_{\bq\nu}+s'\hbar\omega_{\bq'\nu'}-\enk_{m\bk+\bq+\bq'\uparrow}-\enk_{n-\bk\downarrow})(t-\bar{t})/\hbar} \right.  \nonumber \\
+&\left.n^s_{\bq\nu}n^{s'}_{\bq'\nu'}\int_{-\infty}^t d\bar{t} \kappa_{m\bk+\bq+\bq'}(\bar{t})f_{n-\bk\downarrow}(\bar{t}) e^{i(s\hbar\omega_{\bq\nu}+s'\hbar\omega_{\bq'\nu'}-\enk_{m\bk+\bq+\bq'\uparrow}-\enk_{n-\bk\downarrow})(t-\bar{t})/\hbar}\right]
\end{align}
\begin{align}
& \left[\int_{-\infty}^t d\bar{t} \Sigma_{nn\bk}^{>}(t,\bar{t})\mathcal{G}_{nn\bk}^{<}(\bar{t},t)\right]_{1,2}= \frac{2}{N_p^2\hbar^2}\sum_{m\bq\bq'\nu\nu'} \sum_{s,s'=\pm 1}|g_{mn}^{\nu\nu'}(\bk,\bq,\bq')|^2 \times \nonumber \\
&\left[n^{s}_{\bq\nu}n^{s'}_{\bq'\nu'}\int_{-\infty}^t d\bar{t}\left[1-f_{m\bk+\bq+\bq'\uparrow}(\bar{t})\right]\kappa_{n\bk}(\bar{t})e^{-i(s\hbar\omega_{\bq\nu}+s'\hbar\omega_{\bq'\nu'}+\enk_{m\bk+\bq+\bq'\uparrow}+\enk_{n-\bk\downarrow})(t-\bar{t})/\hbar}\right. \nonumber \\
+&\left.n^{s}_{\bq\nu}n^{s'}_{\bq'\nu'}\int_{-\infty}^t d\bar{t} \kappa_{m\bk+\bq+\bq'}(\bar{t})\left[1-f_{n-\bk\downarrow}(\bar{t})\right] e^{-i(s\hbar\omega_{\bq\nu}+s'\hbar\omega_{\bq'\nu'}+\enk_{m\bk+\bq+\bq'\uparrow}+\enk_{n-\bk\downarrow})(t-\bar{t})/\hbar}  \right]
\end{align}
\begin{align}
&\left[\int_{-\infty}^t d\bar{t} \mathcal{G}_{nn\bk}^>(t,\bar{t})\Sigma_{nn\bk}^{<}(\bar{t},t)\right]_{1,2} = -\frac{2}{N_p^2\hbar^2}\sum_{m\bq\bq'\nu\nu'} \sum_{s,s'=\pm 1}|g_{mn}^{\nu\nu'}(\bk,\bq,\bq')|^2 \times \nonumber \\ 
&\left[n^{s}_{\bq\nu}n^{s'}_{\bq'\nu'}\int_{-\infty}^t d\bar{t} \left[1-f_{n\bk\uparrow}(\bar{t})\right]\kappa_{m\bk+\bq+\bq'}(\bar{t}) e^{-i(\enk_{n\bk\uparrow}+\enk_{m-\bk-\bq-\bq'\downarrow}+s\hbar\omega_{\bq\nu}+s'\hbar\omega_{\bq'\nu'})(t-\bar{t})/\hbar}\right. \nonumber \\
+&\left.n^{s}_{\bq\nu}n^{s'}_{\bq'\nu'}\int_{-\infty}^t d\bar{t}\kappa_{n\bk}(\bar{t})\left[1-f_{m-(\bk+\bq+\bq')\downarrow}(\bar{t})\right]e^{-i(\enk_{n\bk\uparrow}+\enk_{m-\bk-\bq-\bq'\downarrow}+s\hbar\omega_{\bq\nu}+s'\hbar\omega_{\bq'\nu'})(t-\bar{t})/\hbar} \right]
\end{align}
\begin{align}
&\left[\int_{-\infty}^t d\bar{t} \mathcal{G}_{nn\bk}^{<}(t,\bar{t})\Sigma_{nn\bk}^{>}(\bar{t},t)\right]_{1,2} = \frac{2}{N_p^2\hbar^2}\sum_{m\bq\bq'\nu\nu'} \sum_{s,s'=\pm 1}|g_{mn}^{\nu\nu'}(\bk,\bq,\bq')|^2 \times \nonumber \\ 
&\left[n^{s}_{\bq\nu}n^{s'}_{\bq'\nu'}\int_{-\infty}^t d\bar{t} f_{n\bk\uparrow}(\bar{t}) \kappa_{m\bk+\bq+\bq'}(\bar{t})e^{i(-\enk_{n\bk\uparrow}-\enk_{m-(\bk+\bq+\bq')\downarrow}+s\hbar\omega_{\bq\nu}+s'\hbar\omega_{\bq'\nu'})(t-\bar{t})/\hbar}\right. \nonumber \\
+&\left.n^{s}_{\bq\nu}n^{s'}_{\bq'\nu'}\int_{-\infty}^t d\bar{t} \kappa_{n\bk}(\bar{t})f_{m-\bk-\bq-\bq'\downarrow}(\bar{t})e^{i(-\enk_{n\bk\uparrow}-\enk_{m-\bk-\bq-\bq'\downarrow}+s\hbar\omega_{\bq\nu}+s'\hbar\omega_{\bq'\nu'})(t-\bar{t})/\hbar}\right]
\end{align}
The calculation of $I_{\kappa}=I^1_{\kappa}+I^2_{\kappa}$ follows a similar strategy: we collect the terms proportional to $\kappa_{n\bk}$ and denotes it as $I^1_{\kappa}$, then we obtain the self energy correction to the electronic eigenvalues, i.e. Eq.~(26). The details are given below
\begin{align}
    I_{\kappa}^1 = -\frac{2i}{N_q^2\hbar} \sum_{m\bq\bq'\nu\nu'}\sum_{s,s'=\pm 1}|g_{mn}^{\nu\nu'}(\bk,\bq,\bq')|^2 &\left[\frac{n^s_{\bq\nu}n^{s'}_{\bq'\nu'}f_{m\bk+\bq+\bq'\uparrow}}{\enk_{n\bk\uparrow}-\enk_{m\bk+\bq+\bq'\uparrow}+s\hbar\omega_{\bq\nu}+s'\hbar\omega_{\bq'\nu'}+i\hbar\eta} \right. \nonumber \\
    +&\frac{n^s_{\bq\nu}n^{s'}_{\bq'\nu'}(1-f_{m\bk+\bq+\bq'\uparrow})}{\enk_{n\bk\uparrow}-\enk_{m\bk+\bq+\bq'\uparrow}-s\hbar\omega_{\bq\nu}-s'\hbar\omega_{\bq'\nu'}+i\hbar\eta} \nonumber \\
    +&\frac{n^s_{\bq\nu}n^{s'}_{\bq'\nu'}f_{m-(\bk+\bq+\bq')\downarrow}}{\enk_{n-\bk\downarrow}-\enk_{m-(\bk+\bq+\bq')\downarrow}+s\hbar\omega_{\bq\nu}+s'\hbar\omega_{\bq'\nu'}+i\hbar\eta} \nonumber \\
    +&\left.\frac{n^s_{\bq\nu}n^{s'}_{\bq'\nu'}(1-f_{m-(\bk+\bq+\bq')\downarrow})}{\enk_{n-\bk\downarrow}-\enk_{m-(\bk+\bq+\bq')\downarrow}-s\hbar\omega_{\bq\nu}-s'\hbar\omega_{\bq'\nu'}+i\hbar\eta}\right] \kappa_{n\bk}\nonumber\\
=-\frac{2i}{N_q^2\hbar} \sum_{m\bq\bq'\nu\nu'}\sum_{s,s'=\pm 1}|g_{mn}^{\nu\nu'}(\bk,\bq,\bq')|^2 &\left[\frac{n^{-s}_{\bq\nu}n^{-s'}_{\bq'\nu'}f_{m\bk+\bq+\bq'\uparrow}+n^{s}_{\bq\nu}n^{s'}_{\bq'\nu'}(1-f_{m\bk+\bq+\bq'\uparrow})}{\enk_{n\bk\uparrow}-\enk_{m\bk+\bq+\bq'\uparrow}-s\hbar\omega_{\bq\nu}-s'\hbar\omega_{\bq'\nu'}+i\hbar\eta} \right. \nonumber \\
+&\left.\frac{n^{-s}_{\bq\nu}n^{-s'}_{\bq'\nu'}f_{m-(\bk+\bq+\bq')\downarrow}+n^{s}_{\bq\nu}n^{s'}_{\bq'\nu'}(1-f_{m-(\bk+\bq+\bq')\downarrow})}{\enk_{n-\bk\downarrow}-\enk_{m-(\bk+\bq+\bq')\downarrow}-s\hbar\omega_{\bq\nu}-s'\hbar\omega_{\bq'\nu'}+i\hbar\eta}\right]\kappa_{n\bk}  \nonumber\\
=-\frac{i}{\hbar} \left(\Sigma^{\rm 2ph}_{n\bk\uparrow}+\Sigma^{\rm 2ph}_{n-\bk\downarrow}\right)\kappa_{n\bk}.
\end{align}
Collecting all terms proportional to $\kappa_{m\bk+\bq+\bq'}$, and denote it as $I^2_{\kappa}$, we can find out the expression of effective attraction and that of phonon-Cooper scatterings. The details are given below
\begin{align}
I_{\kappa}^2 = -\frac{2i}{N_p^2\hbar} \sum_{m\bq\bq'\nu\nu'}\sum_{s,s'=\pm 1}|g_{mn}^{\nu\nu'}(\bk,\bq,\bq')|^2 &\left[ \frac{n^s_{\bq\nu}n^{s'}_{\bq'\nu'}f_{n-\bk\downarrow}}{\enk_{m-(\bk+\bq+\bq')\downarrow}-\enk_{n-\bk\downarrow}+s\hbar\omega_{\bq\nu}+s'\hbar\omega_{\bq'\nu'}+i\hbar\eta}\right. \nonumber \\    
+&\frac{n^s_{\bq\nu}n^{s'}_{\bq'\nu'}(1-f_{n-\bk\downarrow})}{\enk_{m-(\bk+\bq+\bq')\downarrow}-\enk_{n-\bk\downarrow}-s\hbar\omega_{\bq\nu}-s'\hbar\omega_{\bq'\nu'}+i\hbar\eta} \nonumber \\
+& \frac{n^s_{\bq\nu}n^{s'}_{\bq'\nu'}f_{n\bk\uparrow}}{\enk_{m\bk+\bq+\bq'\uparrow}-\enk_{n\bk\uparrow}+s\hbar\omega_{\bq\nu}+s'\hbar\omega_{\bq'\nu'}+i\hbar\eta} \nonumber \\    
+&\left.\frac{n^s_{\bq\nu}n^{s'}_{\bq'\nu'}(1-f_{n-\bk\downarrow})}{\enk_{m\bk+\bq+\bq'\uparrow}-\enk_{n\bk\uparrow}-s\hbar\omega_{\bq\nu}-s'\hbar\omega_{\bq'\nu'}+i\hbar\eta}\right]\kappa_{m\bk+\bq+\bq'} 
\end{align}
In the above equation, we make the replacement $f= 1/2- (1/2-f)$ and $1-f = 1/2+(1/2-f)$
\begin{align}
I_{\kappa}^2 = -\frac{2i}{N_p^2\hbar} \sum_{m\bq\bq'\nu\nu'}\sum_{s,s'=\pm 1}|g_{mn}^{\nu\nu'}(\bk,\bq,\bq')|^2 &\left[ \left(\frac{1}{2}-f_{n-\bk\downarrow}\right) \frac{n^s_{\bq\nu}n^{s'}_{\bq'\nu'} 2(s\hbar\omega_{\bq\nu}+s'\hbar\omega_{\bq'\nu'})}{(\enk_{m-(\bk+\bq+\bq')\downarrow}-\enk_{n-\bk\downarrow}+i\hbar\eta)^2-(s\hbar\omega_{\bq\nu}+s'\hbar\omega_{\bq'\nu'})^2}\right. \nonumber \\ 
+&\left(\frac{1}{2}-f_{n\bk\uparrow}\right) \frac{n^s_{\bq\nu}n^{s'}_{\bq'\nu'} 2(s\hbar\omega_{\bq\nu}+s'\hbar\omega_{\bq'\nu'})}{(\enk_{m\bk+\bq+\bq'\uparrow}-\enk_{n\bk\uparrow}+i\hbar\eta)^2-(s\hbar\omega_{\bq\nu}+s'\hbar\omega_{\bq'\nu'})^2} \nonumber \\
+&\frac{n^s_{\bq\nu}n^{s'}_{\bq'\nu'}}{2(\enk_{m-(\bk+\bq+\bq')\downarrow}-\enk_{n-\bk\downarrow}+s\hbar\omega_{\bq\nu}+s'\hbar\omega_{\bq'\nu'}+i\hbar\eta)}\nonumber \\
+&\frac{n^s_{\bq\nu}n^{s'}_{\bq'\nu'}}{2(\enk_{m-(\bk+\bq+\bq')\downarrow}-\enk_{n-\bk\downarrow}-s\hbar\omega_{\bq\nu}-s'\hbar\omega_{\bq'\nu'}+i\hbar\eta)} \nonumber \\
+&\frac{n^s_{\bq\nu}n^{s'}_{\bq'\nu'}}{2(\enk_{m\bk+\bq+\bq'\uparrow}-\enk_{n\bk\uparrow}+s\hbar\omega_{\bq\nu}+s'\hbar\omega_{\bq'\nu'}+i\hbar\eta)}\nonumber \\
+&\left.\frac{n^s_{\bq\nu}n^{s'}_{\bq'\nu'}}{2(\enk_{m\bk+\bq+\bq'\uparrow}-\enk_{n\bk\uparrow}-s\hbar\omega_{\bq\nu}-s'\hbar\omega_{\bq'\nu'}+i\hbar\eta)} \right]\kappa_{m\bk+\bq+\bq'} \label{eq:I2_kappa_22},     
\end{align}
where the first two line give rise to the effective attraction and the last four lines give rise to the phonon-Cooper pair scattering. Indeed, combining $s=1,s'=1$ and $s'=-1,s'=-1$, the numerator in the first two lines of Eq.~\eqref{eq:I2_kappa_22}, the phonon factor in the numerator becomes $n_{\bq\nu}+n_{\bq'\nu'}+1$ and combining $s=1,s'=-1$ and $s=-1,s'=1$, we get $n_{\bq\nu}-n_{\bq'\nu'}$. As a result, Eq.~\eqref{eq:I2_kappa_22} is equivalent to
\begin{align}
I_{\kappa}^2 =-\frac{i}{\hbar} \Delta^{\rm 2ph}_{n\bk}(1-f_{n\bk\uparrow}-f_{n-\bk\downarrow}) +\Gamma^{\rm C2ph}_{n\bk},  
\end{align}
which recover Eq. (27)--(29) of the main text.

Next we compute the diagonal elements of the collision integrals
\begin{align}
&\left[\int_{-\infty}^t d\bar{t} \Sigma_{nn\bk}^<(t,\bar{t})\mathcal{G}_{nn\bk}^{>}(\bar{t},t)\right]_{1,1} = \frac{2}{N_p^2\hbar^2}\sum_{m\bq\bq'\nu\nu'}\sum_{s,s'=\pm 1} |g_{mn}^{\nu\nu'}(\bk,\bq,\bq')|^2  \times \nonumber \\ 
&\left[ n^{s}_{\bq\nu}n^{s'}_{\bq'\nu'} \int_{-\infty}^t d \bar{t} f_{m\bk+\bq+\bq'\uparrow}(\bar{t})\left[1-f_{n\bk\uparrow}(\bar{t})\right]e^{i(\enk_{n\bk\uparrow}-\enk_{m\bk+\bq+\bq'\uparrow}+s\hbar\omega_{\bq\nu}+s'\hbar\omega_{\bq'\nu'})(t-\bar{t})/\hbar} \nonumber \right. \\
+&\left.n^s_{\bq\nu}n^{s'}_{\bq'\nu'}\int_{-\infty}^t d \bar{t} \kappa_{m\bk+\bq+\bq'}(\bar{t})\kappa_{n\bk}^*(\bar{t})e^{i(\enk_{n\bk\uparrow}-\enk_{m\bk+\bq+\bq'\uparrow}+s\hbar\omega_{\bq\nu}+s'\hbar\omega_{\bq'\nu'})(t-\bar{t})/\hbar} \right]
\end{align}
and 
\begin{align}
&\left[\int_{-\infty}^t d\bar{t} \Sigma_{nn\bk}^>(t,\bar{t})\mathcal{G}_{nn\bk}^{<}(\bar{t},t)\right]_{1,1} =\frac{2}{N_p^2\hbar^2}\sum_{m\bq\bq'\nu\nu'} \sum_{s,s'=\pm 1}|g_{mn}^{\nu\nu'}(\bk,\bq,\bq')|^2  \times \nonumber \\ 
&\left[ n^s_{\bq\nu}n^{s'}_{\bq'\nu'}\int_{-\infty}^t d \bar{t} \left[1-f_{m\bk+\bq+\bq'\uparrow}(\bar{t})\right]f_{n\bk\uparrow}(\bar{t})e^{i(\enk_{n\bk\uparrow}-\enk_{m\bk+\bq+\bq'\uparrow}-s\hbar\omega_{\bq\nu}-s'\hbar\omega_{\bq'\nu'})(t-\bar{t})/\hbar} \nonumber \right.\\
+&\left.n^s_{\bq\nu}n^{s'}_{\bq'\nu'} \int_{-\infty}^t d \bar{t} \kappa_{m\bk+\bq+\bq'}(\bar{t})\kappa_{n\bk}^*(\bar{t})e^{i(\enk_{n\bk\uparrow}-\enk_{m\bk+\bq+\bq'\uparrow}-s\hbar\omega_{\bq\nu}-s'\hbar\omega_{\bq'\nu'})(t-\bar{t})/\hbar} \right]
\end{align}
Collecting the above two terms and take twice its real part, we can recast the equation of motion for $f_{n\bk}$ in the same form as Eq.~(9) of the main text, below is the details
\begin{align}
    I^f &= \frac{4}{N_p^2\hbar} \sum_{m\bq\bq'\nu\nu'} \sum_{s,s'=\pm 1}|g_{mn}^{\nu\nu'}(\bk,\bq,\bq')|^2 \nonumber \\*
    &\left[n^s_{\bq\nu}n^{s'}_{\bq'\nu'}f_{m\bk+\bq+\bq'\uparrow}(1-f_{n\bk\uparrow}){\rm Re}\left[\frac{i}{\enk_{n\bk\uparrow}-\enk_{m\bk+\bq+\bq'\uparrow}+s\hbar\omega_{\bq\nu}+s'\hbar\omega_{\bq'\nu'}+i\hbar\eta}\right] \right. \nonumber \\
    &-n^s_{\bq\nu}n^{s'}_{\bq'\nu'}(1-f_{m\bk+\bq+\bq'\uparrow})f_{n\bk\uparrow} {\rm Re}\left[\frac{i}{\enk_{n\bk\uparrow}-\enk_{m\bk+\bq+\bq'\uparrow}-s\hbar\omega_{\bq\nu}-s'\hbar\omega_{\bq'\nu'}+i\hbar\eta}\right] \nonumber \\
    &+n^s_{\bq\nu}n^{s'}_{\bq'\nu'} {\rm Re} \left[\frac{i\kappa_{m\bk+\bq+\bq'}\kappa_{n\bk}^*}{\enk_{m-(\bk+\bq+\bq')\downarrow}-\enk_{n-\bk\downarrow}+s\hbar\omega_{\bq\nu}+s'\hbar\omega_{\bq'\nu'}+i\hbar\eta}\right]\nonumber \\
    &-\left.n^s_{\bq\nu}n^{s'}_{\bq'\nu'} {\rm Re} \left[\frac{i\kappa_{m\bk+\bq+\bq'}\kappa_{n\bk}^*}{\enk_{m-(\bk+\bq+\bq')\downarrow}-\enk_{n-\bk\downarrow}-s\hbar\omega_{\bq\nu}-s'\hbar\omega_{\bq'\nu'}+i\hbar\eta}\right] \right],
\end{align}
where the first two lines are identical to the Boltzmann-like collision integral, given in Eq. (28) of the main text. The last two term is equivalent to $\frac{2}{\hbar}{\rm Im}\left[\Delta_{n\bk}\kappa^*_{n\bk}\right]$, which can be obtained by combining the sum of $s=1,s'=1$ with $s=-1,s'=-1$ and then $s=1,s'=-1$ with $s=-1,s'=1$, from which the effective interaction in Eq. (29) would appear. As a result
\begin{align}
 I^f = \Gamma_{n\bk}^{\rm e2ph}-\frac{2}{\hbar}{\rm Im}\left[\Delta_{n\bk}^{\rm 2ph*}\kappa_{n\bk}\right].   
\end{align}

\section{Derivation of fourth order term of the TDGL}\label{sec:TDGL_4th}
As mentioned in the main text, the coefficient in the TDGL free energy can be derived from the effective action of the order parameter~\cite{SadeMelo1993}, by the logarithmic expansion of the functional determinant. Here, we  use the perturbative expansion of the equation of motion for $\kappa_\bk$ and $f_\bk$ to derive the coefficients, by comparing it with the standard approach that expands the effective action, we can see the connection between different formalism and understand the different between these formalism. 

In the main text we integrate $\kappa_\bk$ of Eq.~(31) without varying the population in the integrant of Eq.~(32), now we consider the higher order contribution, which arises from integrating Eq.~(32)
\begin{align}
    f_\bk(t)|=f_\bk(t_0)-\frac{2}{\hbar}\int_{t_0}^tdt'  {\rm Im}\left[\Delta^*(t')\kappa_\bk(t')\right]
\end{align}
Inserting this equation as an additional term to the right hand side of  Eq.~(34), we get
\begin{align}
    \kappa_\bk(t)=...+\frac{1}{\hbar^2}\int dt' \int dt'' \Delta(t')e^{-2i\enk_\bk(t-t')/\hbar}2 {\rm Im}\left[\Delta^*(t'')\kappa_\bk(t'')\right] \label{eq:expansion_kappa}
\end{align}
which suggests
\begin{align}
    \Delta(t)=...+&\frac{U}{\hbar^2}\sum_\bk\int dt' \int dt'' \Delta(t')e^{-2i\enk_\bk(t-t')/\hbar}2 {\rm Im}\left[\Delta^*(t'')\kappa_\bk(t'')\right] \nonumber \\
    =...+&\frac{4iU}{\hbar^3}\sum_\bk\int dt' \int dt'' \Delta(t')e^{-2i\enk_\bk(t-t')//\hbar} {\rm Im}\left[\Delta^*(t'')i\int dt'''\Delta(t''')(1-2f_\bk(t''')e^{-2i\enk_\bk(t''-t''')/\hbar})\right] \nonumber  \\
    =...+&\frac{4iU}{\hbar^3}|\Delta(t)|^2\Delta(t)\sum_\bk \int_{t_0}^t  dt e^{2i\enk_\bk(t'-t)/\hbar} \int_{t_0}^{t'} dt'' {\rm Im}\left[i\int_{t_0}^{t''} dt''' e^{2i\enk_\bk(t'''-t'')/\hbar}\right] \nonumber \\
    &= U|\Delta(t)|^2\Delta(t)\sum_{\bk}\frac{{\rm tanh(\beta\enk_\bk/2)}}{4\enk_\bk^3} \label{eq:b_1}.
\end{align}
which recovers the first term in the coefficient $b$ presented in Ref.~\cite{SadeMelo1993}. 
The other contribution comes from expansion of due to the variation of thermal occupation. In fact, if we modify Eq.~(32) by adding an extra relaxation channel $-\Gamma(f_\bk(t)-f_{\rm FD}(E_\bk(t))$, with Bogoliubov quasiparticle energy $E_\bk=\sqrt{\enk_\bk^2+\Delta(t)^2}$ and relaxation rate $\Gamma$. The reason for this additional term is that at every instant, the order parameter $\Delta$ will induce a renormalization of quasiparticle energy to $E_\bk(t)$, additional relaxation mechanism tends to drive the electronic distribution toward the thermal equilibrium at instantaneous energy, which is absent in td-BCS. With this phenomelogical relaxation, we will have 
\begin{align}
    f_\bk(t)|_{\rm relax}=f_\bk(t_0)-2\hbar^{-1}\int_{t_0}^tdt'  {\rm Im}\left[\Delta^*(t')\kappa_\bk(t')\right] -\Gamma\int_{t_0}^tdt' e^{-\Gamma(t-t')}\left[f_{\rm FD}(E_\bk(t))-f_\bk(t)\right],   
\end{align}
where an additional second order correction to the population factor $1-2f_{\bk}$ emerges
\begin{align}
 \delta^{(2)}(1-2f_\bk)=\frac{\beta|\Delta(t)|^2}{4\enk_{\bk}} {\rm sech^2}(\beta\enk_\bk/2),
\end{align}
where $\delta^{(2)}$ represents the correction to second order in the SC gap, which contributes to the extra 3rd term
\begin{align}
\Delta(t)&=...+\frac{U}{i\hbar}\int_{t_0}^{t} \sum_{\bk}d\bar{t} \Delta(t')\delta^{(2)}(1-2f_\bk)e^{-2i\enk_{\bk}(t-t')/\hbar}\nonumber \\
&=...-U|\Delta(t)|^2\Delta(t)\sum_\bk \frac{\beta{\rm sech^2}(\beta\enk_\bk/2)}{8\enk_{\bk}^2}, 
\end{align}
where $\cdots$ represents other corrections resulting from the perturbative expansion discussed in the main text and Eq.~\eqref{eq:b_1}, and we obtain the coefficient $b=\sum_\bk \left[\frac{{\rm tanh}(\beta\enk_\bk/2)}{4\enk_\bk^3}-\frac{\beta{\rm sech^2}(\beta\enk_\bk/2)}{8\enk_{\bk}^2}\right]$ in TDGL~\cite{SadeMelo1993}. This result can be used to explain the difference between the order parameter dynamics obtained from time-dependent  BCS equation, without any dissipation and the one obtained with nonequilibrium Green's function, which includes both coherent and incoherent (relaxation) dynamics in Sentef's work~\cite{Sentef2016}. Indeed, it was found by Sentef that dissipationless equations Eq.~(35)-(36) leads to smaller peak value of $\Delta(t)$ than dissipative equations based on NEFG. Here we can understand this difference from the TDGL Eq.~(34). Below $T_c$, we have $a<0$, the minimal of the Landau free energy appears at $|\Delta|=\sqrt{-\frac{a}{b}}$. The value of $a$ remain unchanged regardless of relaxation term, whereas the coefficient $b$ is larger without dissipation, as a result the peak value of $\Delta $ is smaller without dissipation. This highlight the importance of relaxation, and hence Eq.~(31) and Eq.~(32) can potentially be able to show a further enhanced order parameter. It is important to note that this discrepancy has been analyzed by comparing the gap equation resulting from the steady solution of td-BCS to the self consistent gap equation by Barankov \textit{et al.}~\cite{Barankov2006}. Here we find that by including a relaxation channel to the td-BCS equations, the steady states become equivalent to the BCS gap equation, thereby highlighting the importance of electronic relaxation dynamics. 

\end{document}